\ifdefined\pdfminorversion\pdfminorversion=7\relax\fi
\documentclass[11pt]{article}
\usepackage{amsmath,amsthm,amssymb,amscd}
\usepackage{geometry}
\usepackage{tikz-cd}
\usepackage{booktabs} 
\usepackage{graphicx} 
\usepackage{multirow}
\usepackage{tikz}
\usetikzlibrary{calc,positioning,3d}
\usepackage[normalem]{ulem} 
\usepackage{imakeidx}
\usepackage{makecell}
\usepackage{diagbox}
\usepackage{hyperref}
\usepackage{enumitem}
\makeindex

\usepackage{longtable}
\usepackage{array}
\usepackage[all]{xy}

\newtheorem{theorem}{Theorem}[section]
\newtheorem{lemma}[theorem]{Lemma}
\newtheorem{proposition}[theorem]{Proposition}
\newtheorem{corollary}[theorem]{Corollary}
\theoremstyle{definition}
\newtheorem{definition}[theorem]{Definition}
\newtheorem{example}[theorem]{Example}

\DeclareMathOperator{\im}{im}
\DeclareMathOperator{\rank}{rank}

\DeclareMathOperator{\Lk}{Lk}

\DeclareMathOperator{\Spec}{\mathbf{Spec}}

\newcommand{\figurecaptionspacing}{\par\nointerlineskip\setlength{\abovecaptionskip}{4pt}}
\newcommand{\F}{\mathcal{F}}
\newcommand{\Hh}{\mathcal{H}}
\newcommand{\HH}{\mathbf{H}}
\newcommand{\II}{\mathbf{I}}

\newenvironment{keywords}{\begin{quotation}\noindent\textbf{Key words.}\enspace\ignorespaces}{\end{quotation}}

\newcommand{\articleauthors}{Jian Liu, Xiugui Liu, and Hongsong Feng}
\hypersetup{pdfauthor={\articleauthors}}
\title{Local sheaf spectral analysis of protein-ligand binding energies}
\author{Jian Liu\thanks{Mathematical Science Research Center, Chongqing University of Technology, Chongqing 400054, P. R. China (\href{mailto:liujian@cqut.edu.cn}{\texttt{liujian@cqut.edu.cn}}).}
\and Xiugui Liu\thanks{School of Mathematical Sciences, Nankai University, Tianjin 300071, P. R. China (\href{mailto:xgliu@nankai.edu.cn}{\texttt{xgliu@nankai.edu.cn}}).}
\and Hongsong Feng\thanks{Corresponding author. Department of Mathematics and Statistics, University of North Carolina at Charlotte, Charlotte, NC 28223, USA (\href{mailto:hfeng2@charlotte.edu}{\texttt{hfeng2@charlotte.edu}}).}}
\date{\today}

\begin{document}
\maketitle

\begin{abstract}
Protein--ligand binding affinity depends on the spatial arrangement of atoms at the binding interface. At a fixed distance threshold, distinct arrangements can yield the same contact graph. We develop the persistent local sheaf Laplacian (PLSL) to capture the geometry and topology of atom-centered neighborhoods across scales. At each simplex, the local sheaf Laplacian is unitarily equivalent, up to a degree shift, to the Laplacian of the induced sheaf on its augmented link. Inverse-distance weights in the restriction maps allow the positive spectrum to distinguish geometrically distinct neighborhoods with identical contacts. For two thresholds, the PLSL kernel is naturally isomorphic to the space of local sheaf cohomology classes at the smaller threshold that extend to the larger one. We also construct local harmonic sheaves that recover global sheaf cohomology when local cohomology is concentrated in a single degree. To predict protein--ligand binding affinity, we pool local spectral statistics across atoms at each threshold, separately for the complex and the isolated ligand. A gradient-boosted tree regressor using these local sheaf spectral (LSS) descriptors achieves Pearson correlations of 0.820, 0.800, and 0.843 on PDBbind-v2007, v2013, and v2016, respectively. On ATOM3D, the correlations are 0.626 on LBA30 and 0.796 on LBA60. Averaging LSS predictions with those of a sequence-based model improves correlation and reduces root-mean-square error on all three PDBbind benchmarks and LBA60 but worsens both metrics on LBA30.
\end{abstract}

\begin{keywords}
persistent local sheaf Laplacian, protein–ligand binding affinity, machine learning, topological data analysis, spectral analysis.
\end{keywords}

\section{Introduction}

Protein--ligand binding affinity quantifies the strength of molecular association and is an important determinant of the activity and selectivity of small-molecule therapeutics. Reliable computational estimates of binding affinity can facilitate the prioritization of compounds in virtual screening and guide lead optimization. Conventional approaches, including docking-based scoring functions and free-energy calculations, have contributed substantially to structure-based drug discovery, but achieving a satisfactory balance between predictive accuracy and computational cost remains challenging \cite{kitchen2004docking,wang2015accurate}. With the increasing availability of experimentally characterized protein--ligand complexes, machine learning has become an important alternative for affinity prediction. Models based on molecular descriptors, three-dimensional convolutional neural networks, and graph neural networks have demonstrated considerable potential in learning relationships between molecular structures and binding affinities \cite{ballester2010machine,jimenez2018k,rana2023geometric,song2025ncianet}. A fundamental issue underlying these approaches is how to represent the spatial organization of molecular interactions in a form that is both informative and amenable to machine learning.

Protein--ligand recognition involves a heterogeneous collection of atomic environments rather than a uniform distribution of interactions over the binding interface. The spatial arrangement of neighboring atoms influences the formation of intermolecular contacts, and the organization of these contacts varies substantially across spatial scales. Molecular graphs provide a convenient representation of such relationships, but unweighted contact graphs can coincide for distinct spatial configurations. Even within a single distance threshold, differences in interatomic distances and the arrangement of neighboring atoms may be informative. Mathematical descriptors that capture the organization of local atomic environments and its variation across distance thresholds can therefore provide complementary information for affinity prediction.

Topological data analysis (TDA) offers a systematic approach to characterizing molecular structures at multiple spatial scales. Persistent homology identifies topological features as a filtration evolves, and element-specific topological representations have enabled its successful application to biomolecular learning \cite{cang2018representability,cang2017topologynet}. Persistent Laplacians extend this framework by incorporating spectral information beyond persistent homology, thereby providing additional sensitivity to structural variations during filtration \cite{memoli2022persistent,wang2020persistent}. The multiplicity of the zero eigenvalue determines the corresponding Betti number, while the positive eigenvalues capture additional geometric and structural characteristics beyond those described by homology alone. A range of mathematical representations, including persistent spectral simplicial and hypergraph descriptors, persistent Ricci curvature, and persistent Stanley--Reisner theory, have subsequently been employed for protein--ligand binding affinity prediction \cite{feng2025caml,liu2021persistent,meng2021persistent,wee2021forman}. Although these approaches provide informative multiscale representations, spectral or topological descriptors computed for an entire molecular complex or subcomplex do not explicitly retain atom-centered spectral information. Our previous work on persistent local Laplacians (PLL) addressed this limitation by characterizing the multiscale topological and spectral properties of atom-centered simplicial structures \cite{liu2026pllbinding}. However, the underlying boundary operators of conventional PLL are determined by simplicial incidence relations, with geometric information incorporated primarily through distance-based filtration. This motivates the development of a more flexible mathematical framework that explicitly incorporates local geometric relationships into the construction of spectral operators.

Cellular sheaf theory provides a flexible framework for describing relationships among data attached to a discrete topological space. Unlike conventional simplicial constructions with constant coefficients, a cellular sheaf associates vector spaces with cells and linear restriction maps with their incidence relations. The resulting sheaf Laplacian incorporates these maps into a spectral operator, enabling the underlying relationships to be characterized through spectral analysis \cite{hansen2019sheaves}. Persistent sheaf Laplacians extend this framework to multiscale structures \cite{weiwei2025persistentsheaf} and have been applied to the characterization of protein flexibility and, more recently, protein--ligand binding affinity prediction \cite{hayes2025flexibility,zia2026psll}. In particular, the persistent sheaf Laplacian learning (PSLL) framework incorporates atomic partial charges into sheaf restriction maps and derives descriptors from molecular subcomplexes \cite{zia2026psll}. An alternative motivation for using sheaf theory is to exploit the flexibility of restriction maps to represent structural relationships themselves. Rather than introducing atom-associated physicochemical quantities into the sheaf construction, we investigate how local molecular geometry can be incorporated into a sheaf-based spectral representation and whether such a representation provides useful information beyond conventional local Laplacian descriptors.

In this work, we develop the persistent local sheaf Laplacian (PLSL) to characterize the geometry and topology of atom-centered neighborhoods in biomolecules across spatial scales. We prove that, after a degree shift, the local sheaf Laplacian at a simplex is unitarily equivalent to the Laplacian of the induced sheaf on its augmented link. This equivalence reveals how connectivity and geometry enter the spectrum. Encoding interatomic distances in the sheaf restriction maps allows the positive spectrum to distinguish neighborhoods with identical contact graphs. For two thresholds, we identify the PLSL kernel with the space of local sheaf cohomology classes at the smaller threshold that extend to the larger one. We also construct local harmonic sheaves and prove that they recover global sheaf cohomology when local cohomology is concentrated in a single degree.

We apply this framework to protein--ligand binding affinity prediction. We compute the local spectrum of each atom separately at each distance threshold and pool the resulting statistics to form local sheaf spectral (LSS) descriptors. On each of the three PDBbind benchmarks, degree-one descriptors yield higher Pearson correlations than degree-zero descriptors when averaged over the tested filtration ranges. Averaging the predictions of LSS and a sequence-based model raises the mean Pearson correlation across the three benchmarks from 0.821 to 0.836. On both ATOM3D splits, adding descriptors of the isolated ligand to those of the complex increases the correlation and reduces the root-mean-square error.

The remainder of this paper is organized as follows. Section~\ref{sec:results} presents the prediction results on PDBbind and ATOM3D. Section~\ref{sec:plsl-theory} develops the theory of local sheaf Laplacians, persistence, and local harmonic sheaves. Section~\ref{sec:method} describes the datasets, descriptor construction, and predictive models. Section~\ref{sec:discussion} examines which geometric and topological features local spectra detect and which they miss.

\section{Results}\label{sec:results}

\begin{figure}[!htbp]
\centering
\includegraphics[width=\textwidth,height=.70\textheight,keepaspectratio]{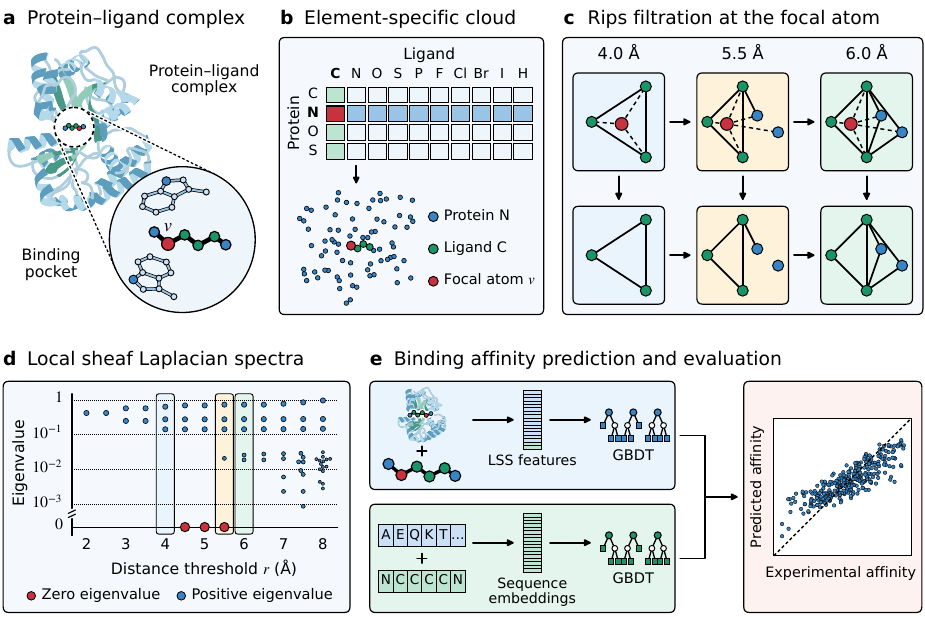}
\figurecaptionspacing
\caption{Predicting protein--ligand binding affinity.
\textbf{\upshape a} PotF bound to putrescine (PDB 1A99).
\textbf{\upshape b} Selection of protein nitrogen and ligand carbon atoms.
\textbf{\upshape c} In each column, removing the red atom and its dashed edges from the top graph gives the link graph below.
\textbf{\upshape d} Local sheaf spectra across the filtration.
\textbf{\upshape e} LSS-Seq averages the structure and sequence predictions. The plot compares this mean with measured affinities on PDBbind-v2016. The dashed line marks exact agreement.}
\label{Fig:concepts}
\end{figure}

We evaluate binding affinity predictions on PDBbind-v2007, v2013, and v2016 and on the ATOM3D LBA30 and LBA60 splits. As Figure~\ref{Fig:concepts} illustrates, we describe each atom by the distances to its neighbors and the contacts among them. We pool these descriptors separately for the complex and the isolated ligand.

\subsection{Binding affinity prediction on PDBbind}

We first evaluated LSS, a protein–ligand binding affinity prediction model based on local sheaf spectral descriptors of molecular structures. The model employs a gradient-boosted decision tree (GBDT) regressor with Complex \(L_1\) + Ligand \(L_1\) features and upper filtration thresholds of \(8\,\text{\AA}\) for the protein–ligand complex and \(6\,\text{\AA}\) for the isolated ligand. Here, \(L_1\) denotes the degree-1 local sheaf Laplacian. Adding the ligand-only descriptors is beneficial to the machine learning performance. The performance enhancement is observed through diverse experiments on the three PDBbind datasets, as shown in \autoref{tab:plsl-filtration-mean-v2007}, \autoref{tab:plsl-filtration-mean-v2013}, and \autoref{tab:plsl-filtration-mean-v2016}.

We trained LSS ten times with different random seeds and compared the predicted binding affinities with experimental measurements. Averaged over the ten runs, the Pearson correlation coefficients (PCCs) were 0.820, 0.800, and 0.843 on PDBbind-v2007, v2013, and v2016, respectively. Across the three benchmarks, the mean PCC was 0.821 and the mean root-mean-square error (RMSE) was 1.871 kcal/mol (\autoref{table:Pearson-values-PDBbind}).

\begin{table}[htb!]
	\small
	\centering
	\begin{tabular}{lccc}
		\toprule
		\textbf{Dataset} &  \textbf{LSS} & \textbf{Transformer} & \textbf{LSS-Seq} \\
		\midrule
		PDBbind-v2007 & 0.820 (1.955) & 0.805 (1.963) & \textbf{0.834 (1.899)} \\
		PDBbind-v2013 & 0.800 (1.960) & 0.790 (1.980) & \textbf{0.816 (1.929)} \\
		PDBbind-v2016 & 0.843 (1.697) & 0.839 (1.700) & \textbf{0.858 (1.655)} \\
		\midrule
		Average & 0.821 (1.871) & 0.811 (1.881) & \textbf{0.836 (1.828)} \\
		\bottomrule
	\end{tabular}
	\caption{Test-set performance on the three PDBbind benchmarks. Each entry gives the Pearson correlation coefficient (PCC) followed by the root-mean-square error (RMSE, in kcal/mol) in parentheses. The consensus equally weights the LSS and Transformer predictions. The Average row gives the unweighted mean across datasets.}
	\label{table:Pearson-values-PDBbind}
\end{table}

To supplement the structure model, we trained a separate regressor on
pretrained protein sequence and ligand SMILES embeddings
\cite{chen2021extracting,rives2021biological}. Section~\ref{sec:models}
describes the embeddings. LSS alone yielded higher
PCC and lower RMSE than this sequence model on each benchmark.
Averaging the two predictions with equal weights produced LSS-Seq.
Relative to LSS alone, the average increased PCC by 0.014--0.016 and
reduced RMSE by 0.031--0.056 kcal/mol across the three test sets.
The consensus reached a mean PCC of 0.836 and mean RMSE of 1.828 kcal/mol.
This gain quantifies the benefit of adding sequence predictions to the
local sheaf spectral model.

\begin{table}[htb!]
	\small
	\centering
	\begin{tabular}{lcccc}
		\toprule
		\textbf{Dataset} &  \textbf{v2007} & \textbf{v2013} & \textbf{v2016} & \textbf{Average}\\
		\midrule
		 LSS-Seq & 0.834& \textbf{0.816} & \textbf{0.858} & \textbf{0.836} \\
		 TopBP-ML \cite{cang2018representability}& 0.818 &  0.804 & 0.848 & 0.823\\
     PerSpect-ML \cite{meng2021persistent}& \textbf{0.836}& 0.793 & 0.840  & 0.823 \\
		 PPS-ML \cite{liu2023persistent}& 0.827 & 0.791 & 0.843  & 0.820\\
		\bottomrule
	\end{tabular}
	\caption{The comparison of our LSS-Seq model (LSS + Transformer) with advanced mathematical machine learning models \cite{cang2018representability, liu2023persistent, meng2021persistent}. The best-performing models are highlighted in bold.}
	\label{table:Pearson-values-average}
\end{table}

\begin{figure}[!htbp]
  \centering
  \includegraphics[width=\linewidth]{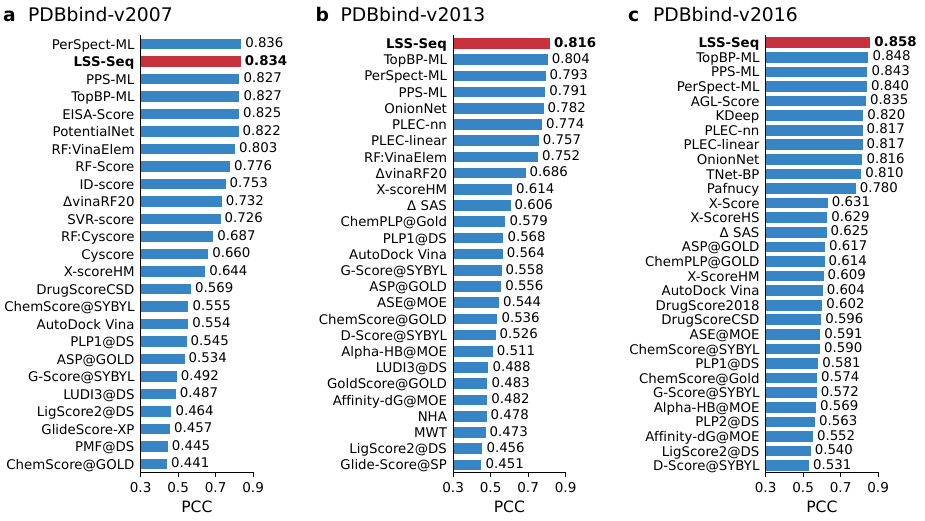}
  \figurecaptionspacing
  \caption{Pearson correlation coefficients (PCC) for LSS-Seq (red) and published methods (blue) on the PDBbind test sets. Methods are ranked within each test set. All bars start at a PCC of 0.3.}
  \label{fig:pdbbind_results}
\end{figure}

The comparison with previously published methods, presented in \autoref{fig:pdbbind_results}, illustrates how consensus averaging affects the relative ranking of models across different benchmarks. We consider a broad range of previously published methods, and our models demonstrate competitive performance across all three PDBbind datasets.

On PDBbind-v2007, our LSS-Seq model achieves a PCC of 0.834, closely matching the 0.836 reported by PersSpect-ML \cite{meng2021persistent} and outperforming the other methods included in the comparison. On PDBbind-v2013, our structure-based model, LSS, achieves a PCC of 0.800, slightly below the 0.804 reported by TopBP-ML \cite{cang2018representability}. In contrast, the consensus model achieves a PCC of 0.816, exceeding the performance of TopBP-ML by 0.012. A similar trend is observed on PDBbind-v2016, where LSS and the consensus model achieve PCC values of 0.843 and 0.858, respectively, compared with 0.848 for TopBP-ML. On PDBbind-v2007, the consensus model also closely approaches the performance of PersSpect-ML, achieving a PCC of 0.834 compared with 0.836. Overall, combining the two models yields improved predictive performance, allowing the consensus model to outperform previously reported methods on two of the three benchmarks.

These results highlight the complementary contributions of LSS structural descriptors and sequence-based evolutionary representations to the predictive performance of LSS-Seq. Notably, the strong performance of the structure-based model and its substantial contribution to the consensus predictions suggest that three-dimensional structural information plays a particularly important role in protein–ligand binding affinity prediction. Furthermore, \autoref{fig:lss-affinity-benchmarks}a illustrates the strong correlations between the binding affinities predicted by LSS-Seq and the corresponding experimental measurements, further demonstrating the effectiveness of our machine learning framework.

\autoref{table:Pearson-values-average} highlights several representative models that leverage topological data analysis (TDA) techniques, including TopBP-ML \cite{cang2018representability}, PerSpect-ML \cite{meng2021persistent}, and PPS-ML \cite{liu2023persistent}. These methods are developed based on persistent homology, persistent Laplacian theory, and persistent path-spectral theory, respectively. While persistent homology represents a classical tool from algebraic topology, the development of these complementary topological and spectral approaches has further expanded the methodological scope of TDA and its applications to molecular learning. Our LSS framework represents another advancement in this direction. Across the three benchmarks, LSS-Seq achieves a mean PCC of 0.836, compared with 0.823 for the closest competing methods, TopBP-ML and PerSpect-ML, among the published results included in the table. Although \autoref{fig:pdbbind_results} provides a broader comparison with previously published methods, these rankings should be interpreted in the context of the specific PDBbind data splits and evaluation protocols reported in the respective studies. In contrast, the direct comparison between our individual models and their consensus provides a more controlled assessment of the contribution of model averaging under a common evaluation protocol.

\subsection{Binding affinity prediction on LBA datasets}

To evaluate the performance of LSS under sequence-based data splits, we employed the ATOM3D LBA30 and LBA60 benchmarks, which impose protein sequence identity thresholds of \(30\%\) and \(60\%\), respectively \cite{townshend2020atom3d}. The LBA30 benchmark therefore enforces a more stringent separation between training and test proteins. We adopted the same Complex \(L_1\) + Ligand \(L_1\) feature configuration for both benchmarks. For each benchmark, we trained ten models using different random seeds and calculated the PCC between the predicted and experimental binding affinity values on the test set for each model. The reported PCC and RMSE values represent the averages across the ten independent runs, as summarized in Table~\ref{tab:lba_plsl_sequence_consensus}.

\begin{figure}[!htbp]
  \centering
  \includegraphics[width=\linewidth]{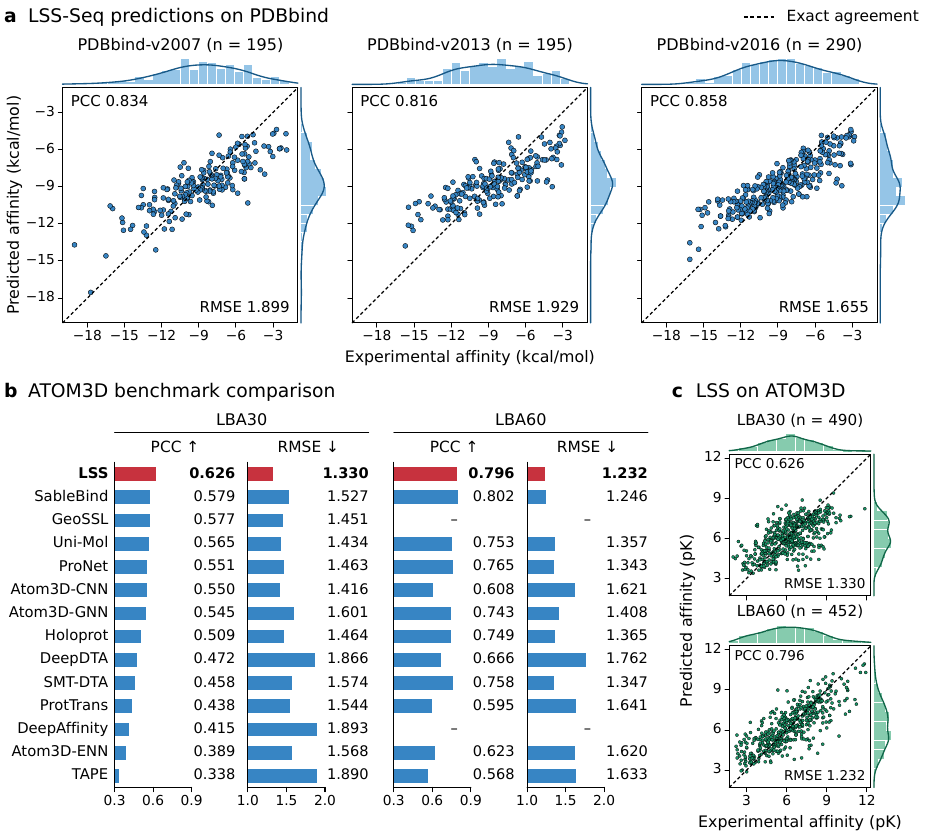}
  \figurecaptionspacing
  \caption{Binding affinity prediction on PDBbind and ATOM3D.
  \textbf{\upshape a}~LSS-Seq on the PDBbind core sets (kcal/mol).
  \textbf{\upshape b}~PCC and RMSE (\(pK\) units) for LSS (red) and selected published methods (blue) \cite{fengliu2026localpathspectral}, ordered by decreasing LBA30 PCC. Bars start at 0.3 for PCC and 1.0 for RMSE. Dashes indicate unreported scores.
  \textbf{\upshape c}~LSS on LBA30 and LBA60 (\(pK\) units). In \textbf{\upshape a} and~\textbf{\upshape c}, histograms show marginal distributions and dashed lines mark exact agreement.}
  \label{fig:lss-affinity-benchmarks}
\end{figure}

The structure-only LSS model achieved PCCs of 0.626 on LBA30 and 0.796 on LBA60 (\autoref{fig:lss-affinity-benchmarks}b). The corresponding RMSEs were 1.330 and 1.232 \(pK\) units. \autoref{fig:lss-affinity-benchmarks}c compares predicted and experimental affinities on both splits. Adding the isolated-ligand \(L_1\) descriptor to the complex \(L_1\) descriptor improved PCC and reduced RMSE on both splits in Table~\ref{tab:lba_plsl_sequence_consensus}. This gain indicates that the isolated ligand contributes useful structural information even when its atoms are already included in the complex point cloud.


Averaging LSS and Transformer predictions increased PCC and reduced RMSE on LBA60. On LBA30, averaging lowered PCC and slightly increased RMSE (Table~\ref{tab:lba_plsl_sequence_consensus}). The gap in PCC between the sequence-only model and LSS was larger on LBA30. Sequence features may transfer less well when test proteins share less sequence identity with training proteins. The two splits also contain different protein--ligand complexes, so these results do not isolate the effect of sequence identity.

\subsection{Performance analysis of local sheaf spectral models}
We examined how the local degree and the upper filtration threshold affect predictive performance.

\paragraph{Effect of local sheaf Laplacian degrees on predictive performance}
Theorem~\ref{thm:lsl-unitary} relates each degree to a different part of the atomic neighborhood. $L_0$ acts on the empty face of the augmented link and summarizes distances from the focal atom to its neighbors in a single scalar. $L_1$ acts on link vertices and also accounts for the weighted edges between them. $L_2$ acts on link edges and incorporates their incidence with link triangles. Each such triangle corresponds to a tetrahedron containing the focal atom in the Vietoris--Rips complex.

Tables~\ref{tab:plsl-filtration-mean-v2007}--\ref{tab:plsl-filtration-mean-v2016} provide complementary summaries: the bottom row averages each feature combination across the seven complex filtration upper bounds, while the rightmost column averages the four \(L_0\) and \(L_1\) combinations at each bound. The two \(L_2\) combinations in Table~\ref{tab:plsl-filtration-mean-v2007} are excluded from the rightmost-column average. For complex-only models, replacing \(L_0\) with \(L_1\) increases the across-bound average PCC from 0.807 to 0.813 on v2007, from 0.791 to 0.797 on v2013, and from 0.835 to 0.838 on v2016. The corresponding RMSE averages change from 1.458 to 1.453, 1.449 to 1.449, and 1.266 to 1.264. The improved correlations suggest that spectral information involving connectivity among link vertices can complement the scalar summary encoded by \(L_0\).

Adding isolated-ligand descriptors improves the across-bound averages for both degrees. For \(L_0\), PCC/RMSE changes from 0.807/1.458 to 0.812/1.452 on v2007, from 0.791/1.449 to 0.794/1.439 on v2013, and from 0.835/1.266 to 0.838/1.255 on v2016. For \(L_1\), the corresponding changes are 0.813/1.453 to 0.817/1.446, 0.797/1.449 to 0.799/1.442, and 0.838/1.264 to 0.843/1.250. The isolated ligand and the complex describe different local environments, and their combination may therefore provide complementary structural information. Comparing the two paired models, \(L_1\) improves average PCC by approximately 0.005 on each dataset; its average RMSE is lower on v2007 and v2016 but slightly higher on v2013.

The degree-two comparison is available for v2007. Complex \(L_2\) averages 0.795/1.506, improving to 0.803/1.488 with ligand \(L_2\); both combinations have lower PCC and higher RMSE than their \(L_1\) counterparts. Thus, adding ligand information also helps \(L_2\), but the higher-degree features do not outperform \(L_1\) on this dataset. Since \(L_2\) additionally involves link triangles and tetrahedra in the original complex, its greater computational cost does not yield an advantage in this comparison. These results motivate the use of complex \(L_1\)+ligand \(L_1\) for the benchmark LSS model, without implying that \(L_2\) was evaluated on v2013 or v2016.

\paragraph{Effect of filtration on predictive performance}
We varied the complex filtration upper bound from 4 to \(10\,\text{\AA}\), while fixing the ligand upper bound at \(6\,\text{\AA}\) (Tables~\ref{tab:plsl-filtration-mean-v2007}--\ref{tab:plsl-filtration-mean-v2016}). Averaged across the four \(L_0\) and \(L_1\) feature combinations at each bound, PCC/RMSE changes from 0.801/1.495 at \(4\,\text{\AA}\) to 0.816/1.437 at \(8\,\text{\AA}\) for v2007, from 0.792/1.458 to 0.797/1.439 for v2013, and from 0.831/1.285 to 0.840/1.250 for v2016. Larger filtration ranges can incorporate additional local geometric and interaction information, although these results do not isolate the contribution of any particular interaction. The rightmost-column averages characterize sensitivity within each dataset; the two \(L_2\) combinations shown for v2007 are excluded from these averages.

The gains are not uniform across datasets or metrics. For v2007, average PCC reaches 0.816 at \(8\,\text{\AA}\) and remains at that rounded value through \(10\,\text{\AA}\), while average RMSE falls further from 1.437 to 1.431. For v2016, average PCC increases from 0.840 to 0.842 and RMSE decreases from 1.250 to 1.243 over the same range. On v2013, average PCC peaks at 0.797 at \(8\,\text{\AA}\) and is 0.796 at 9 and \(10\,\text{\AA}\), while average RMSE remains 1.439 at all three bounds. Thus, increasing the range can still improve RMSE after PCC has largely stabilized, and the best bound depends on the metric and dataset.

For the selected complex $L_1$ + ligand $L_1$ model, we compared PCC/RMSE at complex thresholds of $4$, $8$, and $10\,\text{\AA}$. The respective values are 0.806/1.485, 0.820/1.434, and 0.820/1.429 on v2007. They are 0.797/1.451, 0.800/1.438, and 0.799/1.438 on v2013 and 0.839/1.264, 0.843/1.246, and 0.844/1.241 on v2016. At $8\,\text{\AA}$, PCC is within 0.001 of the best reported value for this combination on each dataset, although the smallest RMSE can occur at a larger bound. We selected $8\,\text{\AA}$ as a common upper bound to retain near-maximum PCC while limiting the additional computation associated with denser complexes.

\section{Local sheaf Laplacians and persistence}\label{sec:plsl-theory}
Consider a binding-site atom $v$ with two neighbors $a$ and $b$ at distances of $3$ and $4\,\text{\AA}$ from $v$, respectively. The neighbors are $5\,\text{\AA}$ apart. The \emph{link} of $v$ records contacts among its neighbors. At a Vietoris--Rips threshold of $4\,\text{\AA}$, the link consists of two isolated vertices. At $5\,\text{\AA}$, an edge joins them even though the neighbors of $v$ remain the same. In our inverse-distance model, this new contact reduces the nullity of the degree-one local sheaf Laplacian from one to zero. The formerly zero eigenvalue becomes positive, and its value depends on all three distances through the sheaf restriction maps. Subsection~\ref{sm:weighted-triangle} gives the calculation for the same geometry with nonuniform singleton factors.

We combine the local Laplacian of Liu, Feng, and Liu~\cite{liu2026local} with cellular sheaf cochains~\cite{hansen2019sheaves}. We show how to compute the full local spectrum on the augmented link, then use harmonic cochains to compare a neighborhood across scales and relate overlapping neighborhoods at a fixed scale.

\subsection{Local sheaf Laplacians and harmonic cochains}\label{sec:plsl-relative}
Let $K$ be a finite simplicial complex with ordered vertices. A cellular sheaf $\F$ assigns a finite-dimensional real or complex inner product space $\F(\tau)$ to each nonempty simplex $\tau$ and a linear restriction $\rho_{\tau,\eta}\colon\F(\tau)\to\F(\eta)$ to each inclusion $\tau\subseteq\eta$. These maps satisfy $\rho_{\tau,\tau}=I$ and $\rho_{\eta,\xi}\rho_{\tau,\eta}=\rho_{\tau,\xi}$. We take orthogonal direct sums and write $T^*$ for the adjoint of a linear map $T$. For a nonempty face $\sigma$, deleting its cofaces leaves the subcomplex $K_{\neg\sigma}=\{\eta\in K:\sigma\nsubseteq\eta\}$. The relative cochains are
\begin{equation}\label{eq:relative}
 C_\sigma^k=C^k(K,K_{\neg\sigma};\F)
 =\bigoplus_{\substack{\tau\supseteq\sigma\\ \dim\tau=k}}\F(\tau).
\end{equation}
The global coboundary $\delta_k$ preserves this support. Its restriction $\delta_{\sigma,k}\colon C_\sigma^k\to C_\sigma^{k+1}$ is given by
\begin{equation}\label{eq:lsl-D}
 (\delta_{\sigma,k}x)_\eta
 =\sum_{\sigma\subseteq\tau\prec\eta}[\eta:\tau]\,\rho_{\tau,\eta}x_\tau .
\end{equation}
Here $\tau\prec\eta$ means that $\tau$ is a facet of $\eta$. If deleting the vertex in position $j$ gives $\tau$, then $[\eta:\tau]=(-1)^j$, counting from zero. The two paths from any codimension-two face give the same restriction with opposite signs. Hence $\delta_{\sigma,k+1}\delta_{\sigma,k}=0$. We write $v$ for $\{v\}$ and take missing differentials to be zero.

\begin{definition}\label{def:lsl-local}
The degree-$k$ \emph{local sheaf Laplacian} at $\sigma$ and its harmonic space are
\begin{equation}\label{eq:lsl-local}
 \Delta_k^{K,\sigma}=\delta_{\sigma,k-1}\delta_{\sigma,k-1}^*
                    +\delta_{\sigma,k}^*\delta_{\sigma,k},
 \qquad \Hh_\sigma^k=\ker\Delta_k^{K,\sigma}\subseteq C_\sigma^k .
\end{equation}
Denote the orthogonal projection onto $\Hh_\sigma^k$ by $P_\sigma^k$.
\end{definition}

\begin{theorem}\label{thm:lsl-hodge}
The local sheaf Laplacian is self-adjoint and positive semidefinite, with
\[
 C_\sigma^k=\im\delta_{\sigma,k-1}\oplus^\perp\Hh_\sigma^k
              \oplus^\perp\im\delta_{\sigma,k}^* .
\]
Sending $h$ to its class $[h]$ gives a canonical isomorphism
\begin{equation}\label{eq:lsl-Hodge}
 \Hh_\sigma^k=\ker\delta_{\sigma,k}\cap\ker\delta_{\sigma,k-1}^*
 \ \cong\ H_\sigma^k:=H^k(K,K_{\neg\sigma};\F).
\end{equation}
Each class has a unique representative of minimum norm. The nullity $\beta_\sigma^k=\dim C_\sigma^k-\rank\delta_{\sigma,k-1}-\rank\delta_{\sigma,k}$ is independent of the stalk metrics.
\end{theorem}
\begin{proof}
The quadratic form is $\|\delta_{\sigma,k-1}^*x\|^2+\|\delta_{\sigma,k}x\|^2$. The two images are orthogonal by the cochain identity, and their common orthogonal complement is the kernel. Every cocycle therefore splits uniquely into a coboundary and $P_\sigma^kx$. The latter represents its class and minimizes the norm by orthogonality. Taking dimensions proves the formula.
\end{proof}

For the restriction $r^k$ to $K_{\neg\sigma}$ in cohomology, the exact sequence of the pair gives
\[
 0\longrightarrow\operatorname{coker} r^{k-1}\longrightarrow H_\sigma^k
 \longrightarrow\ker r^k\longrightarrow0 .
\]
For a path $a$--$v$--$b$ with constant coefficients, $\dim\operatorname{coker} r^0=1$ and $H^1(K)=0$, so $\beta_v^1=1$.

\subsection{Augmented links and weighted spectra}\label{sec:plsl-link}
For $\dim\sigma=p$, let $L=\Lk_K(\sigma)=\{\alpha\in K:\alpha\cap\sigma=\varnothing,\ \sigma\cup\alpha\in K\}$. Include the empty face in dimension $-1$, even if $\sigma$ is maximal. A $k$-coface of $\sigma$ corresponds to a link face of dimension $k-p-1$. Transfer the coface metrics to the \emph{induced sheaf}
\begin{equation}\label{eq:lsl-induced}
 \F_\sigma(\alpha)=\F(\sigma\cup\alpha),\qquad
 \rho^\sigma_{\alpha,\beta}=\rho_{\sigma\cup\alpha,\sigma\cup\beta}.
\end{equation}
Let $d_j$ be the augmented link coboundary and $\widetilde\Delta_j^L=d_{j-1}d_{j-1}^*+d_j^*d_j$, with $d_{-2}=0$. For $z\in\F_\sigma(\varnothing)=\F(\sigma)$, the map $A=d_{-1}$ has $(Az)_i=\rho_{\sigma,\sigma\cup\{i\}}z$ at each link vertex $i$, since $[\{i\}:\varnothing]=1$. Compatibility gives $d_0A=0$.

\begin{theorem}\label{thm:lsl-unitary}
For $k\ge p$, the relative and augmented link operators are unitarily equivalent,
\begin{equation}\label{eq:lsl-conjugacy}
 \Delta_k^{K,\sigma}\simeq_{\mathrm u}\widetilde\Delta_{k-p-1}^L,\qquad
 \Hh_\sigma^k\cong\widetilde H^{k-p-1}(L;\F_\sigma).
\end{equation}
Writing $\Delta_j^L$ for the Laplacian on nonempty link faces alone, we have
\begin{equation}\label{eq:lsl-cases}
 \Delta_k^{K,\sigma}\simeq_{\mathrm u}
 \begin{cases}
 A^*A, & k=p,\\
 \Delta_0^L+AA^*, & k=p+1,\\
 \Delta_{k-p-1}^L, & k\ge p+2 .
 \end{cases}
\end{equation}
\end{theorem}
\begin{proof}
Orient each coface by listing the ordered vertices of $\sigma$ first, followed by the ordered link vertices. This changes the original coordinates only by permutation signs. Set $j=k-p-1$ and define $(U_kx)_\alpha=(-1)^{(p+1)(k-p)}x_{\sigma\cup\alpha}$ in these orientations. By \eqref{eq:lsl-induced}, this is a unitary map onto the augmented link cochains in degree $j$. Deleting a vertex of $\sigma$ gives a face outside the relative support. Each link vertex occurs $p+1$ positions later in the coface, so its incidence sign acquires the factor $(-1)^{p+1}$. The signs in $U_k$ give $U_{k+1}\delta_{\sigma,k}=d_jU_k$, including $j=-1$. Taking adjoints proves the spectral equivalence. The cochain isomorphism and Theorem~\ref{thm:lsl-hodge} give the cohomology statement. Only link degrees $-1$ and $0$ involve $A$.
\end{proof}

\begin{corollary}\label{prop:lsl-spectrum}
At a vertex $v$, the spectrum of $\Delta_1^{K,v}$ is obtained from that of $d_0^*d_0$ by replacing $\rank A$ zero eigenvalues with the squares of the nonzero singular values of $A$, counted with multiplicity.
\end{corollary}
\begin{proof}
The relation $d_0A=0$ gives $\im A\subseteq\ker d_0$. On $\im A$, the local operator acts by $AA^*$, and on its orthogonal complement, it acts by $d_0^*d_0$.
\end{proof}

\begin{figure}[!htbp]
\centering
\includegraphics[width=\linewidth,trim=0bp 3.1bp 0bp 0bp,clip]{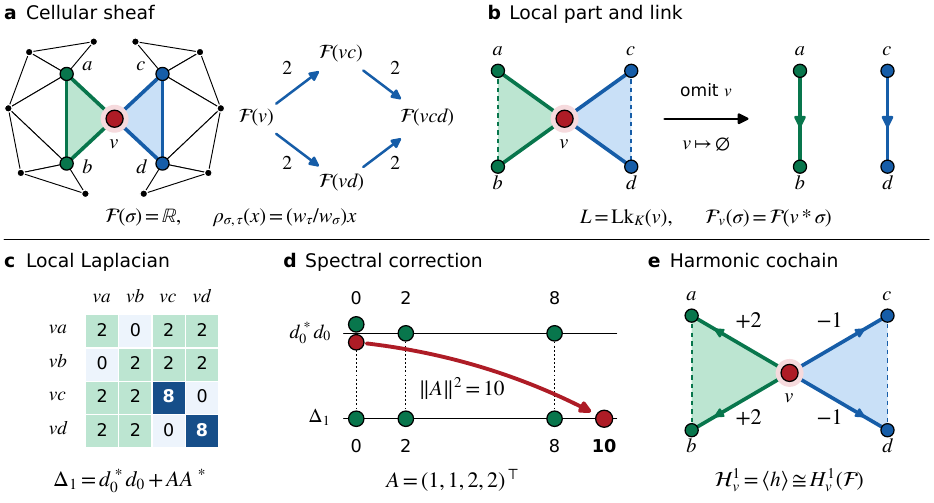}
\figurecaptionspacing
\caption{From cofaces to a local harmonic cochain. (a) For a scalar sheaf, write $vc$ for $\{v,c\}$ and similarly for other faces. Take $w_{vc}=w_{vd}=2$, $w_{vcd}=4$, and all other weights equal to one. The arrows give the ratios in \eqref{eq:lsl-weight}. (b) Removing $v$ from each coface preserves its stalk and sends $v$ to the empty face. (c)--(d) The column $A=(1,1,2,2)^{\mathsf T}$ moves one zero eigenvalue to $10$. (e) In the order $va,vb,vc,vd$, the vector $(2,2,-1,-1)^{\mathsf T}$ spans the remaining kernel.}
\label{fig:lsl-overview}
\end{figure}

For the two link edges in Figure~\ref{fig:lsl-overview}, a zero mode of $d_0^*d_0$ has the form $(x,x,y,y)^{\mathsf T}$. The condition $A^*h=0$ adds the equation $2x+4y=0$. Omitting the empty face would therefore count two local classes instead of one.

We now specialize Corollary~\ref{prop:lsl-spectrum} to the scalar weights used in the molecular descriptors. Give each stalk the Euclidean metric on $\mathbb R$. For a nonzero singleton factor $f(i)$ and a nonzero symmetric pair factor $\Phi(i,j)$, we set
\begin{equation}\label{eq:lsl-weight}
 w_\tau=\prod_{i\in\tau} f(i)\prod_{\{i,j\}\subseteq\tau}\Phi(i,j),
 \qquad \rho_{\tau,\eta}=w_\eta/w_\tau .
\end{equation}
Each unordered pair occurs once. The ratios telescope along nested faces. Dividing all induced weights by $w_{\{v\}}$ leaves the maps unchanged and gives
\begin{equation}\label{eq:lsl-induced-weight}
 w_\alpha^{(v)}=\frac{w_{\{v\}\cup\alpha}}{w_{\{v\}}}
 =\prod_{i\in\alpha} b_i\prod_{\{i,j\}\subseteq\alpha}\Phi(i,j),
 \qquad b_i=f(i)\Phi(v,i).
\end{equation}
The center factor $f(v)$ cancels, while every center-to-neighbor factor $\Phi(v,i)$ remains. Restricting the original sheaf directly to the link would lose these factors.

\begin{proposition}\label{prop:lsl-scalar}
The weights in \eqref{eq:lsl-weight} give the same local Betti numbers as the constant real sheaf. Changing only their signs preserves every eigenvalue. If the link of $v$ has $c$ connected components and at least one vertex, then we have
\begin{equation}\label{eq:lsl-split}
 \beta_v^1=c-1,\qquad
 \Spec^+(\Delta_1^{K,v})=\{\|b\|^2\}\uplus\Spec^+(d_0^*d_0).
\end{equation}
Here $b=(b_i)_{i\in L^{(0)}}$ is indexed by the link vertices, $\Spec^+$ denotes the positive spectrum, and $\uplus$ is multiset union. For isolated $v$, $\Delta_0^{K,v}=[0]$ and $C_v^k=0$ for $k\ge1$.
\end{proposition}
\begin{proof}
Let $W_k$ be diagonal with entries $w_\tau$ on the $k$-cofaces of $\sigma$ and let $B_k$ be the unweighted relative coboundary. Then $\delta_{\sigma,k}=W_{k+1}B_kW_k^{-1}$. This is a cochain isomorphism, and the change between weights of equal magnitude is orthogonal. On a link edge $[i,j]$, the equation $(d_0 x)_{ij}=0$ reads $x_i/b_i=x_j/b_j$. Thus $\dim\ker d_0=c$ for a nonempty link. The column $A=b$ has rank one and squared singular value $\|b\|^2$. Apply Corollary~\ref{prop:lsl-spectrum}. For an isolated vertex, only the empty face remains.
\end{proof}

For distinct points, the inverse-distance choice $\Phi(i,j)=1/\|x_i-x_j\|_2$ follows the scalar construction of Wei and Wei~\cite{weiwei2025persistentsheaf}. We use $f(i)=1$ for all atoms. In this model, the connectivity determines the degree-one nullity, while distances enter both terms of the positive spectrum in \eqref{eq:lsl-split}.

\subsection{Persistence across two scales}\label{sec:plsl-persistence}
Let $K_s\subseteq K_t$ belong to a finite filtration with a common vertex order and a sheaf on its largest complex. Stalks, maps, and metrics on common simplices are fixed. Use a subscript $a$ for the construction at scale $a$ and set $C_{\sigma,a}^\bullet=0$ if $\sigma\notin K_a$. For fixed $\sigma$, abbreviate $C_a^j=C_{\sigma,a}^j$ and write $\delta_{a,j}$ for the local differential. Restriction $r_\sigma^{s,t}\colon C_t^\bullet\to C_s^\bullet$ discards cofaces absent at $s$. It commutes with the coboundaries because every face of an early simplex is early. The cohomology map therefore runs from the later scale to the earlier one.

Write $r^j$ for the degree-$j$ restriction. We identify $C_s^k$ with its image under $(r^k)^*$ and split the columns of the later differential, retaining all rows. This gives
\[
 C_t^k=C_s^k\oplus\ker r^k,\qquad \delta_{t,k}=[\,X\ \ Y\,].
\]
\begin{definition}\label{def:lap}
The \emph{persistent local sheaf Laplacian} on $C_s^k$ is
\begin{equation}\label{eq:lap}
 \Delta_k^{\sigma;s,t}
 =\delta_{s,k-1}\delta_{s,k-1}^*+X^*(I-YY^\dagger)X ,
\end{equation}
where $Y^\dagger$ is the Moore--Penrose inverse. Its nullity is the persistent local Betti number $\beta_\sigma^{k;s,t}$.
\end{definition}

The projector $I-YY^\dagger$ removes the part of $Xx$ that can be canceled by choosing coefficients on the new cofaces. Equation~\eqref{eq:lap} applies the persistent sheaf construction~\cite{weiwei2025persistentsheaf} to \eqref{eq:relative}. Its second term is the generalized Schur complement of the new block in $\delta_{t,k}^*\delta_{t,k}$~\cite{memoli2022persistent}. In harmonic coordinates, restriction is represented by the transfer
\begin{equation}\label{eq:plsl-transfer}
 T_\sigma^{k;s,t}=P_{\sigma,s}^k r^k|_{\Hh_{\sigma,t}^k}
 \colon\Hh_{\sigma,t}^k\longrightarrow\Hh_{\sigma,s}^k .
\end{equation}

\begin{theorem}\label{thm:hodge}
For $s\le t$, the persistent kernel satisfies
\begin{equation}\label{eq:ker}
 \ker\Delta_k^{\sigma;s,t}=\im T_\sigma^{k;s,t}
 \ \cong\ \im\bigl(H_{\sigma,t}^k\longrightarrow H_{\sigma,s}^k\bigr).
\end{equation}
For fixed $s$ and $t\le u$, $\Delta_k^{\sigma;s,t}\preceq\Delta_k^{\sigma;s,u}$ in the positive semidefinite order. In particular, the kernels decrease by inclusion.
\end{theorem}
\begin{proof}
Minimizing $\|Xx+Yw\|^2$ over the new coordinates $w$ gives
\begin{equation}\label{eq:energy}
 \langle x,\Delta_k^{\sigma;s,t}x\rangle
 =\|\delta_{s,k-1}^*x\|^2+\min_{r^k z=x}\|\delta_{t,k}z\|^2 .
\end{equation}
Zero energy means that $x$ is co-closed at $s$ and has a closed extension $z$ at $t$. Restriction makes $x$ closed at $s$. Replacing $z$ by its harmonic representative changes its restriction by a coboundary, so projection at $s$ recovers $x$. Conversely, if $x=T_\sigma^{k;s,t}h$, write $r^kh=x+\delta_{s,k-1}a$. Then $h-\delta_{t,k-1}(r^{k-1})^*a$ is a closed extension of $x$. Theorem~\ref{thm:lsl-hodge} now gives \eqref{eq:ker}. Restricting any extension at $u$ to $t$ cannot increase its coboundary norm. Taking minima proves the order assertion.
\end{proof}

\begin{corollary}\label{prop:link}
For $\sigma\in K_s$ of dimension $p$, $\Delta_k^{\sigma;s,t}$ is unitarily equivalent to the persistent operator in degree $k-p-1$ on the two augmented links with the induced sheaf, for $k\ge p$. At a vertex, if $\Delta_0^{L;s,t}$ uses only nonempty link faces, then we have
\begin{equation}\label{eq:persistent-correction}
 \Delta_1^{v;s,t}\simeq_{\mathrm u}\Delta_0^{L;s,t}+A_s A_s^* .
\end{equation}
The spectral replacement in Corollary~\ref{prop:lsl-spectrum} holds with $A_s$.
\end{corollary}
\begin{proof}
The signed coface identifications in Theorem~\ref{thm:lsl-unitary} agree on common simplices, so they commute with restriction and preserve both terms of \eqref{eq:energy}. In link degree zero, the empty face adds only the early lower term. Each $A_s z$ extends to the cocycle $A_t z$, so $\im A_s\subseteq\ker\Delta_0^{L;s,t}$. Splitting off this subspace gives the claim.
\end{proof}

For the scalar weights, the persistent nullity can be read directly from the two link graphs.

\begin{proposition}\label{prop:plsl-components}
Let $s\le t$, let $v\in K_s$, and suppose that the factors in \eqref{eq:lsl-weight} are fixed throughout the filtration. Write $L_a=\Lk_{K_a}(v)$ for $a\in\{s,t\}$. If $L_s$ has at least one vertex, let $m$ count the connected components of $L_t$ that contain a vertex of $L_s$. Then we have
\begin{equation}\label{eq:plsl-components}
 \beta_v^{1;s,t}=m-1 .
\end{equation}
If $L_s$ has no vertices, then $\beta_v^{1;s,t}=0$.
\end{proposition}
\begin{proof}
By the edge equation in the proof of Proposition~\ref{prop:lsl-scalar}, a late cocycle is determined by one constant $x_i/b_i$ on each component of $L_t$. Restriction to $L_s$ retains exactly $m$ independent constants. If $L_s$ has a vertex, its coboundaries form the line spanned by $A_s(1)$, which extends to $A_t(1)$. In the ratio coordinates, this line consists of the common constant on all $m$ components. Taking the quotient and applying Theorem~\ref{thm:hodge} gives \eqref{eq:plsl-components}. If $L_s$ has no vertices, the early degree-one space is zero.
\end{proof}

The two single-scale nullities alone do not determine persistence. Take $v=(0,0)$ and neighbors $(1,0)$, $(0,1)$, and $(-1.5,0)$ with unit singleton factors and inverse-distance pair factors. At $s=1$, the first two neighbors form separate components. At $t=1.5$, they are joined and the third neighbor appears as an isolated link vertex. Both links have two components and hence nullity one. Only the component containing the first two neighbors meets the early link, so $m=1$ and the persistent nullity is zero.

At $s=t=r$, \eqref{eq:lap} reduces to \eqref{eq:lsl-local}. We write $L_k(v;r)$ for the resulting matrix in augmented link coordinates and $\beta_k(v;r)$ for its nullity. The LSS models concatenate statistics of these single-threshold spectra over $r$. The two-scale operators with $s<t$ are not used as additional predictors. Figure~\ref{fig:sm-comparison} in Section~\ref{sm:examples} illustrates how the filtration threshold, the choice of complex, and the rank of a restriction map affect local spectra.

\subsection{Local harmonic sheaves and global cohomology}\label{sec:harmonic}
The transfer in \eqref{eq:plsl-transfer} compares a single face at two thresholds. We now fix the threshold and ask how much the local spectra at all faces tell us about $H^\bullet(K;\F)$. A unitary twist illustrates their limitations. Tensoring $\F$ with a rank-one sheaf whose incidence maps are unitary can change global cohomology while preserving every local eigenvalue.

\begin{proposition}\label{prop:twist}
Let $\mathcal U$ be a sheaf of rank $r$ with unitary incidence maps. For every nonempty face $\sigma$ and every degree $q$, we have
\begin{equation}\label{eq:twist}
 \Delta_q^{K,\sigma}(\F\otimes\mathcal U)\ \simeq_{\mathrm u}\ \Delta_q^{K,\sigma}(\F)\otimes I_r.
\end{equation}
\end{proposition}
\begin{proof}
Identify $\mathcal U(\sigma)$ with the standard rank-$r$ Hilbert space. On each coface $\eta\supseteq\sigma$, the map $I\otimes\mathcal U_{\sigma,\eta}$ identifies $\F(\eta)\otimes\mathcal U(\sigma)$ with $\F(\eta)\otimes\mathcal U(\eta)$. These maps intertwine the local differentials by composition and the adjoints by unitarity.
\end{proof}

\begin{example}\label{ex:cycle}
Orient a four-cycle cyclically and give every vertex and edge the stalk $\mathbb R$. Take all incidence maps to be $1$ except the restriction from vertex $1$ to the closing edge $[4,1]$, which is $\epsilon\in\{1,-1\}$. Proposition~\ref{prop:twist} gives identical local spectra at every face for both choices. A global section satisfies $x_1=x_2=x_3=x_4=\epsilon x_1$. Since the coboundary is a square matrix, its kernel and cokernel have equal dimension. Thus the global Betti pair changes from $(1,1)$ to $(0,0)$ when $\epsilon$ changes from $1$ to $-1$. The negative twist cannot arise from the scalar ratios in \eqref{eq:lsl-weight}, since ratios telescope around a loop.
\end{example}

The missing information in Example~\ref{ex:cycle} is how the local spaces are related along the cycle. To retain this information, we construct maps between harmonic spaces at incident faces. A cochain map preserves cocycles but may change their minimum-norm representatives, so we first show that harmonic projection respects composition.

\begin{lemma}\label{lem:projection}
Let $C^\bullet\xrightarrow{S}E^\bullet\xrightarrow{T}F^\bullet$ be cochain maps between finite-dimensional inner product complexes. In a fixed degree $k$, let $P_C,P_E,P_F$ project onto the corresponding harmonic spaces. The map $S_{\mathrm h}=P_E S^k|_{\im P_C}$ represents $H^k(S)$ under the Hodge isomorphisms. With analogous notation for $T$, we have
\[
 (TS)_{\mathrm h}=T_{\mathrm h}S_{\mathrm h},\qquad
 \|S_{\mathrm h}\|\le\|S^k\|.
\]
\end{lemma}
\begin{proof}
For harmonic $h$, the cocycle $S^kh$ differs from $P_E S^kh$ by a coboundary. Both represent $H^k(S)[h]$. Applying $T^k$ preserves their exact difference, which $P_F$ annihilates. The norm bound follows from orthogonal projection.
\end{proof}

For $\sigma\subseteq\tau$, every coface of $\tau$ is a coface of $\sigma$. Thus $J_{\tau\sigma}\colon C_\tau^\bullet\hookrightarrow C_\sigma^\bullet$ is a cochain inclusion. Its induced map in cohomology runs from cofaces to faces. Taking the adjoint in harmonic coordinates gives a map in the sheaf direction.

\begin{definition}\label{def:local-harmonic-sheaf}
For a fixed degree $q$, we set
\begin{equation}\label{eq:transfer}
 \HH^q(\F)(\sigma)=\Hh_\sigma^q,\qquad
 B_{\tau\sigma}^q=P_\sigma^qJ_{\tau\sigma}|_{\Hh_\tau^q},
 \qquad R_{\sigma\tau}^q=(B_{\tau\sigma}^q)^* .
\end{equation}
We call the assignment of these stalks and restrictions $R_{\sigma\tau}^q$ the \emph{local harmonic sheaf} of $\F$ in degree $q$. Each stalk inherits the cochain inner product.
\end{definition}

\begin{theorem}\label{thm:harmonic}
For nonempty faces $\sigma\subseteq\tau\subseteq\eta$, we have
\[
 B_{\tau\sigma}^q B_{\eta\tau}^q=B_{\eta\sigma}^q,
 \qquad R_{\tau\eta}^q R_{\sigma\tau}^q=R_{\sigma\eta}^q.
\]
Thus the maps $B^q$ define a cellular cosheaf and the maps $R^q$ define a cellular sheaf.
\end{theorem}
\begin{proof}
Apply Lemma~\ref{lem:projection} to $J_{\tau\sigma}J_{\eta\tau}=J_{\eta\sigma}$ to obtain the composition law for $B^q$. Taking adjoints gives the law for $R^q$, and each identity inclusion acts as the identity.
\end{proof}

To apply $R_{\sigma\tau}^q$, retain only the cofaces of $\tau$ and project onto $\Hh_\tau^q$. For constant coefficients, this realizes the local homology sheaf in harmonic coordinates~\cite{lslCB,lslRobinson}. Even a single edge $e=[u,v]$ shows why the edge stalk is needed. With the constant real sheaf, $\Hh_u^1=\Hh_v^1=0$ but $\Hh_e^1=\mathbb R$.

To relate these sheaves to global cohomology, we combine the signed inclusions $J_{\tau\sigma}$ with the sheaf coboundary in a double complex. Its two filtrations yield a local-to-global spectral sequence~\cite[Chapter~5]{lslWeibel}. For a sheaf $\mathcal G$ on $K$, we write $\Delta_p(K;\mathcal G)=\delta_{p-1}\delta_{p-1}^*+\delta_p^*\delta_p$ for its global sheaf Laplacian.

\begin{theorem}\label{thm:recovery}
For $p,q\ge0$, there is a finite spectral sequence
\begin{equation}\label{eq:recovery}
 E_2^{-p,q}\ \cong\ \ker\Delta_p(K;\HH^q(\F))
 \quad\Longrightarrow\quad H^{q-p}(K;\F).
\end{equation}
If $\Hh_\sigma^q=0$ for every nonempty $\sigma$ and every $q\ne d$, then we have
\begin{equation}\label{eq:single}
 H^k(K;\F)\ \cong\ \ker\Delta_{d-k}(K;\HH^d(\F)).
\end{equation}
Here a degree outside the cochain range contributes the zero space.
\end{theorem}
\begin{proof}
Form $X^{-p,q}=\bigoplus_{\dim\sigma=p} C_\sigma^q$. The horizontal differential $\partial$ sums the inclusions $J_{\tau\sigma}$ with coefficients $[\tau:\sigma]$ for $\sigma\prec\tau$. These inclusions commute with the vertical coboundary $D=\bigoplus_\sigma\delta_{\sigma,\bullet}$. Hence $\partial+(-1)^p D$ is a differential of total degree one on $q-p$.

At fixed $q$, collect terms belonging to a single $q$-simplex $\eta$. The horizontal complex is the ordinary simplicial chain complex of the full simplex on $\eta$, tensored with $\F(\eta)$. Only horizontal degree zero survives. Summing its vertex copies identifies that homology with $\F(\eta)$. The induced vertical map on the sum over $\eta$ is exactly $\delta_q$. This computes the total cohomology as $H^\bullet(K;\F)$.

Taking vertical cohomology first gives $E_1^{-p,q}=\bigoplus_{\dim\sigma=p}\Hh_\sigma^q$. Its differential is the signed sum of the $B^q_{\tau\sigma}$ in \eqref{eq:transfer}. This is the adjoint of the coboundary of $\HH^q(\F)$. Its homology in degree $p$ therefore has harmonic representatives in $\ker\Delta_p(K;\HH^q(\F))$. Both filtrations are finite. With a single nonzero row, every higher differential vanishes and there is only one graded piece in each total degree.
\end{proof}

When several rows occur, the second page still bounds each global Betti number. For $0\le k\le\dim K$, we have
\begin{equation}\label{eq:bound}
 \dim H^k(K;\F)\ \leq\
 \sum_{p=0}^{\dim K-k}\dim\ker\Delta_p(K;\HH^{p+k}(\F)).
\end{equation}
Each limiting term is a subquotient of its second-page term. Equality for all $k$ follows if all higher differentials vanish.

\begin{example}\label{ex:two}
Consider the two triangles $T_1=[v,a,b]$ and $T_2=[v,c,d]$ in Figure~\ref{fig:lsl-overview}, with $w_{vc}=w_{vd}=2$, $w_{vcd}=4$, and all other weights equal to one. Orient the radial edges away from $v$. Each edge lies in one triangle, so its local differential is invertible. Each outer vertex has a single link edge and an exact augmented complex. At $v$, the harmonic line is spanned by $h=(2,2,-1,-1)^{\mathsf T}$. Only $E_2^{-2,2}=\mathbb R^2$ and $E_2^{0,1}=\langle h\rangle$ survive to the second page.

For $u=(x,y)$ on the two triangles, lift $\partial u$ to $z\in X^{-1,1}$ by $z_e=w_e u_T/w_T$, where $T$ is the unique triangle containing $e$. Then $Dz=\partial u$, so the total differential of $u+z$ is $\partial z$. Its component at $v$ is $(-x,-x,-y/2,-y/2)^{\mathsf T}$. Projection onto $\langle h\rangle$ gives $d_2^{\mathrm{seq}}(x,y)=(y-4x)h/10$. This map is onto, leaving $H^0(K;\F)\cong\mathbb R$ and $H^1(K;\F)=0$. The local class at $v$ therefore contributes no global degree-one class.
\end{example}

\section{Methods}\label{sec:method}
We use the single-threshold spectra from Section~\ref{sec:plsl-link} to construct descriptors for protein--ligand complexes and isolated ligands. We train separate regressors on these structural descriptors and on molecular sequence embeddings, then average their predictions for the LSS-Seq model.

\subsection{Datasets}


The PDBbind database \cite{liu2015pdb} is a widely recognized, curated resource that systematically collects experimentally determined 3D structures of protein–ligand complexes alongside their corresponding binding affinity data, e.g., dissociation constants $K_d$, inhibition constants $K_i$, and Gibbs free energy changes $\Delta G$. We consider three widely used benchmark datasets PDBbind-v2007, PDBbind-v2013, and PDBbind-v2016 to test the performance of our LSS method on protein–ligand binding affinity prediction. We also evaluate LSS on the ATOM3D LBA30 and LBA60 splits, defined by protein sequence identity thresholds of \(30\%\) and \(60\%\), respectively \cite{townshend2020atom3d}. \autoref{table:datasets-information} gives the sample counts for all five benchmarks.

\begin{table}[htb!]
  \small
  \centering
  \begin{tabular}{lrrrr}
    \toprule
    Dataset & Total & Training & Validation & Test \\
    \midrule
    PDBbind-v2007 \cite{cheng2009comparative} & 1,300 & 1,105 & -- & 195 \\
    PDBbind-v2013 \cite{li2014comparative} & 2,959 & 2,764 & -- & 195 \\
    PDBbind-v2016 \cite{su2018comparative} & 4,057 & 3,767 & -- & 290 \\
    LBA30 \cite{townshend2020atom3d} & 4,463 & 3,507 & 466 & 490 \\
    LBA60 \cite{townshend2020atom3d} & 4,463 & 3,563 & 448 & 452 \\
    \bottomrule
  \end{tabular}
  \caption{Number of protein--ligand complexes in each benchmark split.
  A dash indicates that no separate validation split is listed.}
  \label{table:datasets-information}
\end{table}

\subsection{Local sheaf spectral descriptors for protein--ligand complexes}
\label{sec:plsl-complex-features}

\paragraph{Element-specific point clouds}
We construct point clouds from the three-dimensional coordinates of protein and ligand atoms. We retain each protein heavy atom within $12\,\text{\AA}$ of at least one ligand atom. We then group protein and ligand atoms by element using the ordered sets
\begin{align*}
  \mathcal E_{\mathrm P} &= (\mathrm C,\mathrm N,\mathrm O,\mathrm S), \\
  \mathcal E_{\mathrm L} &= (\mathrm C,\mathrm N,\mathrm O,\mathrm S,\mathrm P,
    \mathrm F,\mathrm{Cl},\mathrm{Br},\mathrm I,\mathrm H).
\end{align*}
For each of the 40 possible ordered element pairs \((a,b)\), let \(P_a\) and \(Q_b\) denote the retained protein atoms of element \(a\) and the ligand atoms of element \(b\), respectively. We construct an element-specific point cloud \(X_{ab}\) by combining their atomic coordinates. When atoms from the two molecular components occupy identical coordinates, they are represented by a shared geometric vertex, while their original molecular assignments and multiplicities are retained for subsequent feature aggregation. This element-pair decomposition enables us to characterize local structural environments associated with specific combinations of protein and ligand elements, while preserving the distinction between the two molecular components.

\paragraph{Local sheaf Laplacian along the filtration}
For each element pair with nonempty protein and ligand atom sets, the Vietoris--Rips filtration of the corresponding point cloud is given by
\[
  K_r=\operatorname{VR}(X_{ab};r),
\]
where \(r\) denotes the filtration threshold. We evaluate the filtration at 17 distance thresholds,
\[
  r_m=(2+0.5m)\,\text{\AA},\qquad m=0,\ldots,16.
\]
An edge is included in the complex when the Euclidean distance between its endpoints does not exceed \(r\), and a higher-dimensional simplex is included whenever all of its constituent edges are present. This construction captures the evolution of local atomic neighborhoods across multiple spatial scales, incorporating both intra-molecular and inter-molecular geometric relationships.

At each threshold $r$, we use the diagonal case $s=t=r$ of \eqref{eq:lap}. The link of $v$ has vertex set $N_r(v)=\{i\ne v:\|x_i-x_v\|_2\le r\}$. Each link edge $\{i,j\}$ corresponds to the triangle $\{v,i,j\}$ of $K_r$. For a Rips complex, the link is the clique complex on the neighbors, so constructing $L_1$ requires only this neighbor graph.

We measure distances in angstroms. For distinct vertices, we set $w_{ij}=\Phi(i,j)=\|x_i-x_j\|_2^{-1}$ and $f(i)=1$. Equation~\eqref{eq:lsl-induced-weight} gives $b_i=w_{vi}$ and $w_{\{i,j\}}^{(v)}=w_{vi}w_{vj}w_{ij}$. In the coordinates of Theorem~\ref{thm:lsl-unitary}, write $D_0=d_{-1}=A$ and $D_1=d_0$. The empty face has link degree $-1$ and local degree zero. With the link edges oriented from $i$ to $j$ for $i<j$, the induced maps have entries
\begin{align}
  (D_0)_i &= w_{vi}, \qquad i\in N_r(v), \\
  (D_1)_{(i,j),k}
    &= w_{ij}\bigl(-w_{vj}\,\delta_{ik}
                    +w_{vi}\,\delta_{jk}\bigr),
       \qquad \{i,j\}\in \Lk_{K_r}(v),\quad i<j,
\end{align}
where $\delta_{ik}$ is the Kronecker delta. Each row of $D_1$ annihilates the column $D_0$. The resulting degree-one matrix is
\begin{equation}
  L_1(v;r)=D_0D_0^{\mathsf T}+D_1^{\mathsf T}D_1.
  \label{eq:plsl-complex-local-l1}
\end{equation}
This symmetric positive semidefinite matrix has order $\lvert N_r(v)\rvert$. By Proposition~\ref{prop:lsl-scalar}, its nullity is $c-1$ for a nonempty link with $c$ connected components. If $N_r(v)$ is empty, the degree-one space has dimension zero.

The degree-two comparison uses $D_2=d_1$ from link edges to link triangles. For $i<j<\ell$, the row associated with $[i,j,\ell]$ acts on an edge cochain $x$ by
\[
 (D_2x)_{ij\ell}=w_{vi}w_{ij}w_{i\ell}x_{j\ell}
 -w_{vj}w_{ij}w_{j\ell}x_{i\ell}
 +w_{v\ell}w_{i\ell}w_{j\ell}x_{ij}.
\]
Thus $L_2(v;r)=D_1D_1^{\mathsf T}+D_2^{\mathsf T}D_2$. This step requires triangles in the link, or equivalently tetrahedra containing $v$ in $K_r$.

\paragraph{Atom-level spectral descriptors}
Let $\Lambda_k^+(v;r)$ denote the multiset of strictly positive eigenvalues of $L_k(v;r)$. Alongside the local Betti number $\beta_k(v;r)$, we record the smallest positive eigenvalue using the convention
\[
  \lambda_k^+(v;r)=
  \begin{cases}
    \min\Lambda_k^+(v;r), & \Lambda_k^+(v;r)\ne\varnothing,\\
    0, & \Lambda_k^+(v;r)=\varnothing.
  \end{cases}
\]
In degree one, we write $\Lambda^+(v;r)=\Lambda_1^+(v;r)$ and form the nine-component descriptor
\begin{equation}
\begin{aligned}
  \mathbf s(v;r)=\biggl(&\beta_1(v;r),\,
     \lambda_1^+(v;r),\,
     \sum_{\lambda\in\Lambda^+(v;r)}\lambda,\,
     \operatorname{mean}(\Lambda^+(v;r)),\,
     \operatorname{median}(\Lambda^+(v;r)),\\
     &\operatorname{sd}(\Lambda^+(v;r)),\,
     \operatorname{var}(\Lambda^+(v;r)),\,
     \max \Lambda^+(v;r),\,
     \sum_{\lambda\in\Lambda^+(v;r)}\lambda^2\biggr).
\end{aligned}
\label{eq:plsl-complex-spectral-statistics}
\end{equation}
When $\Lambda^+(v;r)$ is empty, we retain the nullity and set the other eight entries to zero. We use population normalization for the variance and standard deviation. Taking the trace of \eqref{eq:plsl-complex-local-l1} and summing the squared entries of $D_0$ and $D_1$ gives
\begin{equation}\label{eq:plsl-trace}
 \sum_{\lambda\in\Lambda^+(v;r)}\lambda
 =\sum_{i\in N_r(v)}w_{vi}^2
 +\sum_{\{i,j\}\in E_r(v)}w_{ij}^2(w_{vi}^2+w_{vj}^2),
\end{equation}
where $E_r(v)$ is the set of unordered link edges. The first term measures contacts with $v$ and the second depends on distances between its neighbors.

\paragraph{Protein- and ligand-side aggregation} To preserve the distinction between protein and ligand contributions, we aggregate the atom-level spectral descriptors separately for the two molecular components within each element-specific point cloud. Specifically, the spectral descriptor associated with each geometric vertex is assigned to the original atoms occupying that coordinate. Let \(G\in\{P_a,Q_b\}\) denote either the protein-side or ligand-side atom group. We calculate the componentwise sum and mean of the corresponding atom-level descriptors:
\begin{equation}
  \mathbf S_G(r)=\sum_{u\in G}\mathbf s(v(u);r),
  \qquad
  \mathbf M_G(r)=\frac{1}{\lvert G\rvert}\mathbf S_G(r),
\end{equation}
where \(v(u)\) denotes the geometric vertex associated with atom \(u\). The sum and mean capture complementary aspects of the local spectral information: the former reflects the overall contribution of each molecular component, whereas the latter characterizes its average local spectral properties. If either element group is absent from the corresponding point cloud, its feature block is set to zero.

Finally, we concatenate the aggregated descriptors across all element pairs, molecular components, aggregation statistics, filtration thresholds, and spectral statistics to obtain a fixed-dimensional representation of each protein--ligand complex. Using all 17 filtration thresholds from \(2\) to \(10\,\text{\AA}\), the resulting descriptor contains
\[
  4\times 10\times 2\times 2\times 17\times 9
  =24{,}480
\]
features per complex. This element-specific local sheaf spectral representation provides a multiscale characterization of the protein--ligand binding environment and serves as the structural input for our downstream machine learning models.

\subsection{Local sheaf spectral descriptors for isolated ligands}
\label{sec:plsl-ligand-features}

\paragraph{Ligand point cloud and local spectra}
For each ligand, we use the atomic coordinates to construct a point cloud from all atoms with elements in \(\mathcal E_{\mathrm L}\), including hydrogen. The point cloud contains only ligand atoms. We use the same unit atom weights and inverse-distance pair weights as in Section~\ref{sec:plsl-complex-features}. For the ligand descriptors, we construct Vietoris--Rips complexes at nine distance thresholds from \(2\) to \(6\,\text{\AA}\), with an increment of \(0.5\,\text{\AA}\):
\[
  r_m=(2+0.5m)\,\text{\AA},\qquad m=0,\ldots,8.
\]
At each threshold, we compute the local spectrum centered at each atom in the ligand point cloud. The element groups defined below are applied after the local spectra have been computed.

For each ligand vertex \(v\), the degree-zero local sheaf Laplacian acts on the one-dimensional space generated by the empty simplex of its augmented link and is given by
\begin{equation}
  L_0(v;r)=D_0^{\mathsf T}D_0
    =\left[\sum_{i\in N_r(v)} w_{vi}^2\right].
  \label{eq:plsl-ligand-local-l0}
\end{equation}
For degree one, we use Eq.~\eqref{eq:plsl-complex-local-l1}. For each degree \(k\in\{0,1\}\), we form the nine-component spectral vector \(\mathbf s_k(v;r)\) using Eq.~\eqref{eq:plsl-complex-spectral-statistics}, with \(\beta_k(v;r)=\dim\ker L_k(v;r)\) and the positive spectrum of \(L_k(v;r)\). For \(L_0\), the positive spectrum consists of the single scalar in Eq.~\eqref{eq:plsl-ligand-local-l0} whenever that scalar is positive. For an isolated vertex, the \(L_0\) eigenvalue is zero and \(\beta_0=1\).

\paragraph{Element-group aggregation}
We use the following 13 element groups, in their concatenation order: \{C\}, \{N\}, \{O\}, \{S\}, \{C,N\}, \{C,O\}, \{C,S\}, \{N,O\}, \{N,S\}, \{O,S\}, \{N,P\}, \{F,Cl,Br,I\}, \{C,O,N,S,F,P,Cl,Br,I\}. These groups can overlap. Hydrogen contributes to the local geometry through the ligand point cloud, but only atoms belonging to a listed element group contribute directly to its pooled descriptor. For a group \(G\), let \(Q_G\) denote the set of original ligand atoms whose elements belong to \(G\). For each degree \(k\in\{0,1\}\) and filtration threshold \(r\), we compute the componentwise sum and mean of the corresponding atom-level spectral descriptors:
\begin{equation}
  \mathbf S_{G,k}(r)=\sum_{u\in Q_G}\mathbf s_k(v(u);r),
  \qquad
  \mathbf M_{G,k}(r)=\frac{\mathbf S_{G,k}(r)}{\lvert Q_G\rvert}.
\end{equation}
Both vectors are set to zero when \(Q_G\) is empty. Concatenating the blocks in element-group, aggregation, threshold, and spectral-statistic order gives
\[
  13\times2\times9\times9=2{,}106
\]
features per ligand for each degree.

For the model reported in \autoref{table:Pearson-values-PDBbind}, we combine the degree-one complex descriptors with the degree-one ligand descriptors. The complex descriptors use 13 filtration thresholds from \(2\) to \(8\,\text{\AA}\), at \(0.5\,\text{\AA}\) intervals, and therefore contain
\[
  4\times10\times2\times2\times13\times9=18{,}720
\]
features. The ligand descriptors use the nine thresholds from \(2\) to \(6\,\text{\AA}\), giving \(2{,}106\) features. Concatenating these two representations yields
\[
  18{,}720+2{,}106=20{,}826
\]
features for the Complex \(L_1\) + Ligand \(L_1\) model.

\subsection{Sequence features and predictive models}\label{sec:predictive-models}

\paragraph{Molecular sequence embeddings}
We encode the protein sequence with ESM-2 \cite{lin2023evolutionary} and average the final-layer embeddings over the sequence to obtain a 1,280-dimensional vector. We encode the ligand's SMILES string with model-CPZ \cite{chen2021extracting} and retain the 512-dimensional embedding of the first token. Concatenating the two vectors gives 1,792 sequence features per complex. Section~\ref{sec:models} describes both encoders.

\paragraph{Gradient boosting regression}
We train two gradient-boosted decision tree (GBDT) regressors to predict binding affinity. The LSS regressor uses the 20,826 structural features from the complex and the isolated ligand. The sequence regressor uses the 1,792 features from the two molecular encoders. For each benchmark, we train each regressor ten times with different random seeds and the hyperparameters in \autoref{table:GBDT-parameters}.

\paragraph{Consensus prediction}
For each test complex, let \(\widehat y_{\mathrm{LSS}}\) and \(\widehat y_{\mathrm{Seq}}\) denote the binding affinities predicted by the structural and sequence regressors, respectively. The LSS-Seq model predicts their arithmetic mean, given by
\begin{equation}\label{eq:lss-seq-consensus}
  \widehat y_{\text{LSS-Seq}} = \frac{1}{2}\bigl(\widehat y_{\mathrm{LSS}}+\widehat y_{\mathrm{Seq}}\bigr).
\end{equation}
We compare each model's predictions with experimental affinities using PCC and RMSE, defined in Section~\ref{sec:metrics}.

\begin{table}[htb!]
	\small
	\centering
	\begin{tabular}{lr@{\qquad}lr}
		\toprule
		Parameter & Value & Parameter & Value \\
		\midrule
		Number of trees & 30,000 & Learning rate & 0.002 \\
		Maximum tree depth & 7 & Subsample fraction & 0.8 \\
		Minimum samples to split & 5 & Maximum features per split & \texttt{sqrt} \\
		\bottomrule
	\end{tabular}
	\caption{GBDT hyperparameters for both regressors. The \texttt{sqrt} setting uses the square root of the number of input features to determine how many features to consider at each split.}
	\label{table:GBDT-parameters}
\end{table}


\section{Discussion}\label{sec:discussion}
Across the three PDBbind datasets, degree-one descriptors gave higher average correlations than degree-zero descriptors. We would like to provide interpretation of how local sheaf spectral describe data.

\begin{figure}[!htb]
	\centering
	\includegraphics[width=\linewidth]{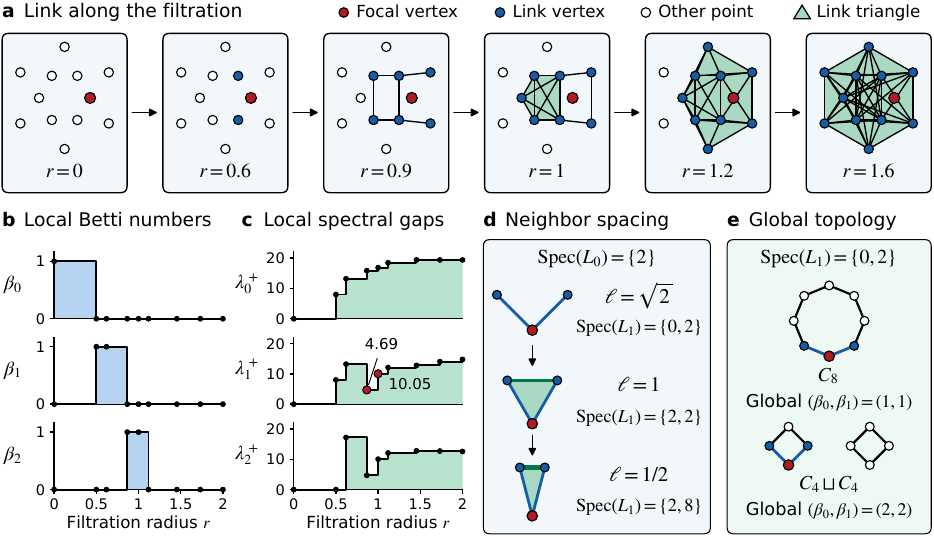}
	\figurecaptionspacing
	\caption{What local sheaf spectra detect.
	\textbf{\upshape a}~Vertices, edges, and triangles of the link at six Vietoris--Rips radii.
	\textbf{\upshape b}~Local Betti numbers in degrees $0$, $1$, and $2$.
	\textbf{\upshape c}~In each degree, $\lambda_k^+$ is the smallest positive eigenvalue if one exists and zero otherwise. Red dots mark $\lambda_1^+$ at $r=\sqrt{3}/2$ and $r=1$.
	\textbf{\upshape d}~At $r=1.1$, both neighbors remain one unit from the focal vertex as their separation $\ell$ decreases. The width of the green link edge is proportional to $1/\ell$. Spectra include multiplicities.
	\textbf{\upshape e}~At the same threshold, a regular octagon and two disjoint squares of unit side length have identical local spectra at every vertex but different global Betti numbers.}
	\label{Fig:local_sheaf_figure}
\end{figure}

\paragraph{Interpretability of local sheaf spectral descriptors}
In Figure~\ref{Fig:local_sheaf_figure}a--c, we track the link and local sheaf spectra of a focal vertex $v$ along a Vietoris--Rips filtration. The 12 points form two concentric regular hexagons of radii $0.5$ and $1$. The outer hexagon is rotated by $30^\circ$ relative to the inner one, and $v$ is the rightmost inner vertex. All examples in the figure use unit singleton factors and inverse-distance pair factors.

Theorem~\ref{thm:lsl-unitary} identifies local degrees zero, one, and two with the empty face, vertices, and edges of the augmented link. At $r=0.5$, the link consists of two disconnected vertices, so $\beta_1=1$. At $r=\sqrt{3}/2$, the link is connected and has one independent cycle. Thus $\beta_1$ drops to zero and $\beta_2$ rises to one. At $r=\sqrt{5}/2$, link triangles fill the cycle and $\beta_2$ returns to zero.

Between $r=\sqrt{3}/2$ and $r=1$, the degree-one nullity stays zero while the smallest positive eigenvalue $\lambda_1^+$ increases from approximately $4.69$ to $10.05$. At the same two thresholds, the contribution $\|b\|^2$ from the empty face increases from $15.88$ to $16.88$. By \eqref{eq:lsl-split}, both observed gaps therefore come from the weighted edges of the link. The weighted link spectra distinguish these neighborhoods even though they have the same component count.

\paragraph{Comparison of \(L_0\) and \(L_1\) Laplacians}
The degree-zero operator in \eqref{eq:plsl-ligand-local-l0} has just one eigenvalue, $\lambda_0(v;r)=\sum_{i\in N_r(v)}\|x_v-x_i\|_2^{-2}$. For a nonisolated atom, the minimum, sum, mean, median, and maximum of its positive spectrum all equal $\lambda_0(v;r)$. The sum of squares is $\lambda_0(v;r)^2$, and the variance and standard deviation vanish. At an isolated atom, the eigenvalue is zero. Thus several of the nine degree-zero statistics contain the same information.

Equation~\eqref{eq:lsl-split} shows how this scalar enters $L_1$. Whenever neighbors are present, the empty face contributes one copy of $\lambda_0(v;r)$, and $D_1^{\mathsf T}D_1$ contributes the remaining positive eigenvalues. Consider two neighbors at distances $a$ and $b$ from $v$ with $a,b\le r$. If their mutual distance $\ell$ exceeds $r$, the spectrum of $L_1$ is $\{0,\lambda_0\}$. If $\ell\le r$, the link gains one edge and the spectrum becomes $\{\lambda_0/\ell^2,\lambda_0\}$, counting multiplicities.

In Figure~\ref{Fig:local_sheaf_figure}d, we fix $a=b=1$ and $r=1.1$, so $\lambda_0=2$ throughout. Decreasing $\ell$ from $\sqrt{2}$ to $1$ connects the two link vertices and removes the zero eigenvalue. At $\ell=1/2$, the same edge has twice the weight, so the trace of $L_1$ rises from $4$ to $10$ by \eqref{eq:plsl-trace}.

This distinction helps interpret the higher average PCC of the $L_1$ models on the three PDBbind benchmarks. It does not identify which individual spectral statistics account for that difference.

\paragraph{Limitations of local spectral descriptors}
Different global structures can produce identical local spectra, even before pooling. Figure~\ref{Fig:local_sheaf_figure}e compares a regular octagon of unit side length with two unit squares placed far enough apart that no edge joins them at $r=1.1$. The resulting complexes are $C_8$ and $C_4\sqcup C_4$. Each vertex has two neighbors at unit distance and no link edge. Every vertex therefore has degree-zero spectrum $\{2\}$ and degree-one spectrum $\{0,2\}$. With the same element assignments, the sum and mean descriptors at this threshold coincide, although the global Betti pairs are $(1,1)$ and $(2,2)$.

The LSS descriptors retain eigenvalues but discard the maps between overlapping neighborhoods. Section~\ref{sec:harmonic} shows what these maps add. The local harmonic sheaf bounds the global Betti numbers by \eqref{eq:bound} and recovers global cohomology when the local classes lie in a single degree. Section~\ref{sm:persistent} extends this analysis to two thresholds. Whether these maps improve binding affinity prediction remains an open question.

\section*{Data Availability}
The data and code for this study are available at \url{https://github.com/hfeng2uncc/LSS}. The PDBbind datasets are available at \url{https://www.pdbbind-plus.org.cn/}.

\section*{Acknowledgements}
This work was supported in part by the National Natural Science Foundation of China (NSFC Grant No.~12401080), the Science and Technology Research Program of Chongqing Municipal Education Commission (Grant No. KJQN202601151), the Scientific Research Foundation of Chongqing University of Technology, and start-up and faculty research funding from the University of North Carolina at Charlotte.

\clearpage
\appendix
\section*{Supporting Information}
\renewcommand{\thesection}{S\arabic{section}}
\renewcommand{\thetable}{S\arabic{table}}
\renewcommand{\thefigure}{S\arabic{figure}}
\setcounter{table}{0}
\setcounter{figure}{0}
\numberwithin{equation}{section}
\renewcommand{\theHtable}{supplement.\arabic{table}}
\renewcommand{\theHfigure}{supplement.\arabic{figure}}

\section{Additional results on protein-ligand binding energy prediction datasets}

This section provides detailed feature and filtration comparisons for the local sheaf spectral (LSS) model and additional results for the Transformer-based sequence model and their consensus (LSS-Seq).

\subsection{PDBbind datasets}
\begin{figure}[!htbp]
  \centering
  \includegraphics[width=\linewidth,trim=0bp 11.5bp 0bp 0bp,clip]{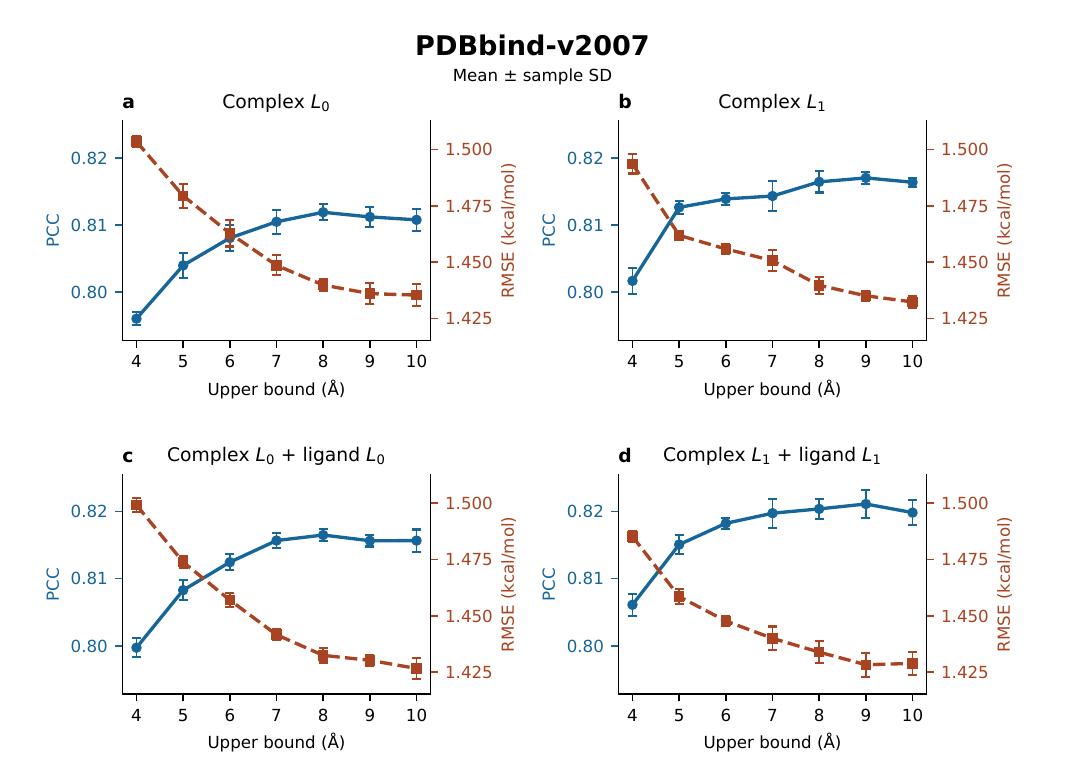}
  \figurecaptionspacing
  \caption{Effect of the upper filtration threshold on PDBbind-v2007.
    Panels (a)--(d) show complex \(L_0\), complex \(L_1\), complex \(L_0\) plus ligand \(L_0\), and complex \(L_1\) plus ligand \(L_1\), respectively.
    Blue circles show PCC (left axis), and orange squares show RMSE (right axis).
    Error bars indicate \(\pm\) one sample standard deviation across five random seeds.}
  \label{fig:filtration-metrics-v2007}
\end{figure}

\begin{figure}[!htbp]
  \centering
  \includegraphics[width=\linewidth,trim=0bp 11.5bp 0bp 0bp,clip]{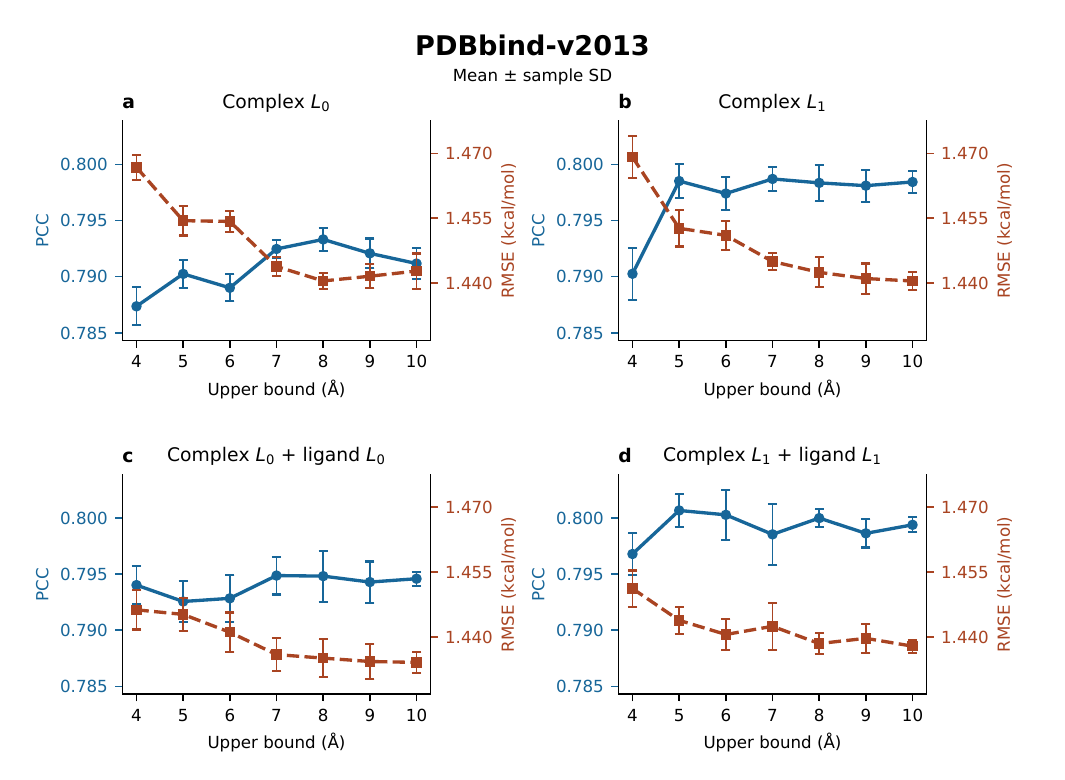}
  \figurecaptionspacing
  \caption{Effect of the upper filtration threshold on PDBbind-v2013.
    Panels (a)--(d) show complex \(L_0\), complex \(L_1\), complex \(L_0\) plus ligand \(L_0\), and complex \(L_1\) plus ligand \(L_1\), respectively.
    Blue circles show PCC (left axis), and orange squares show RMSE (right axis).
    Error bars indicate \(\pm\) one sample standard deviation across five random seeds.}
  \label{fig:filtration-metrics-v2013}
\end{figure}

\begin{figure}[!htbp]
  \centering
  \includegraphics[width=\linewidth,trim=0bp 11.5bp 0bp 0bp,clip]{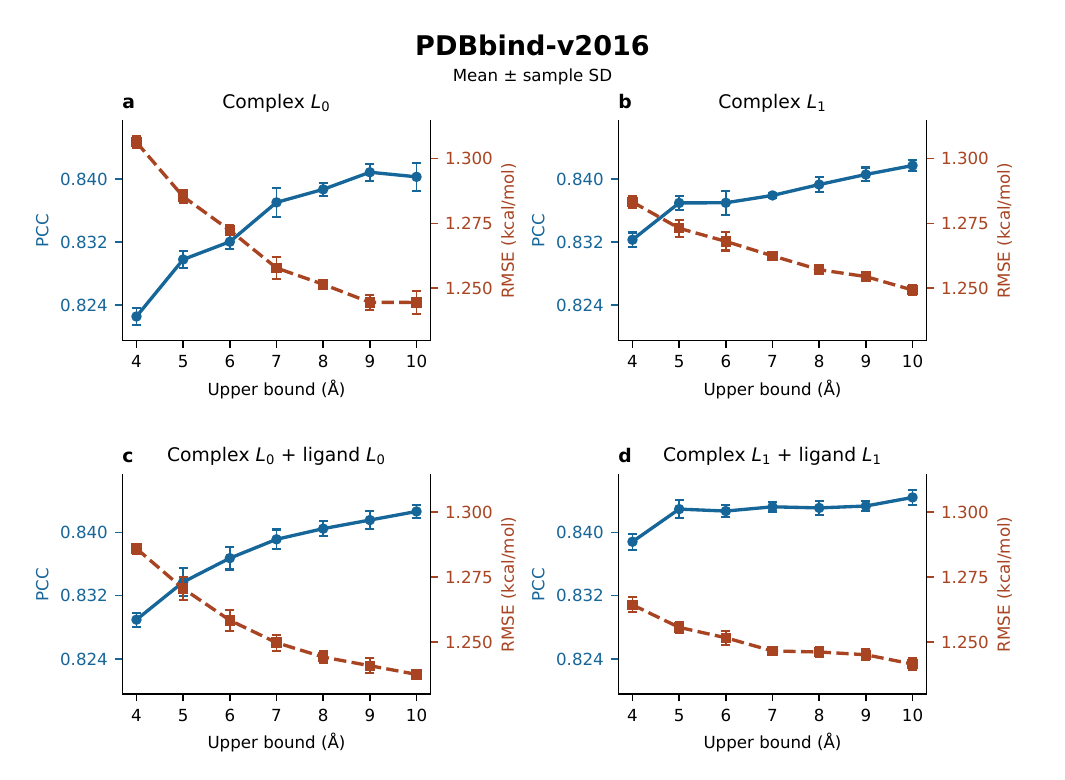}
  \figurecaptionspacing
  \caption{Effect of the upper filtration threshold on PDBbind-v2016.
    Panels (a)--(d) show complex \(L_0\), complex \(L_1\), complex \(L_0\) plus ligand \(L_0\), and complex \(L_1\) plus ligand \(L_1\), respectively.
    Blue circles show PCC (left axis), and orange squares show RMSE (right axis).
    Error bars indicate \(\pm\) one sample standard deviation across five random seeds.}
  \label{fig:filtration-metrics-v2016}
\end{figure}

We varied the upper complex filtration threshold from \(4\) to
\(10\,\text{\AA}\) and fixed the upper ligand threshold at
\(6\,\text{\AA}\). Tables~\ref{tab:plsl-filtration-mean-v2007}--\ref{tab:plsl-filtration-mean-v2016}
report the mean PCC and RMSE over five random seeds.
Figures~\ref{fig:filtration-metrics-v2007}--\ref{fig:filtration-metrics-v2016}
show the degree-zero and degree-one results with error bars of
\(\pm\) one sample standard deviation.

The tables provide the individual feature-combination results and their
averages, while the figures show variability across runs. At the displayed
precision, the highest PCC for combined complex and ligand \(L_1\) features
occurs at \(9\), \(5\), and \(10\,\text{\AA}\) for v2007, v2013, and v2016,
respectively. For the matched \(L_0\) features, the lowest RMSE occurs at
\(10\,\text{\AA}\) on all three datasets, with a tie at \(9\,\text{\AA}\)
for v2013. These detailed extrema complement the cross-threshold comparisons
in the main text.

\begin{table}[htbp]
  \centering
  \caption{Effect of the upper filtration threshold on PDBbind-v2007.
    Each entry reports the mean Pearson correlation coefficient (PCC) and
    root mean squared error (RMSE) in parentheses, averaged across five random seeds.
    The complex filtration starts at \(2\,\text{\AA}\) with a step size of
    \(0.5\,\text{\AA}\). The ligand filtration ends at \(6\,\text{\AA}\).
    The Average column gives the unweighted mean of the displayed scores across the four \(L_0\) and \(L_1\) feature combinations at each threshold; the \(L_2\) combinations are excluded.
    The bottom row averages each feature combination across the seven thresholds.}
  \label{tab:plsl-filtration-mean-v2007}
  \footnotesize
  \setlength{\tabcolsep}{1pt}
  \begin{tabular}{@{}rccccccc@{}}
    \toprule
    \shortstack{Upper bound\\(\AA)} & \shortstack{Complex\\\(L_0\)} & \shortstack{Complex\\\(L_1\)} & \shortstack{Complex \(L_0\)\\+ ligand \(L_0\)} & \shortstack{Complex \(L_1\)\\+ ligand \(L_1\)} & \shortstack{Complex\\\(L_2\)} & \shortstack{Complex \(L_2\)\\+ ligand \(L_2\)} & Average \\
    \midrule
    4 & 0.796 (1.503) & 0.802 (1.494) & 0.800 (1.499) & 0.806 (1.485) & 0.780 (1.547) & 0.794 (1.517) & \textbf{0.801 (1.495)} \\
    5 & 0.804 (1.479) & 0.813 (1.462) & 0.808 (1.474) & 0.815 (1.459) & 0.788 (1.527) & 0.799 (1.504) & \textbf{0.810 (1.469)} \\
    6 & 0.808 (1.463) & 0.814 (1.456) & 0.812 (1.457) & 0.818 (1.448) & 0.797 (1.505) & 0.804 (1.489) & \textbf{0.813 (1.456)} \\
    7 & 0.810 (1.449) & 0.814 (1.451) & 0.816 (1.442) & 0.820 (1.440) & 0.799 (1.496) & 0.807 (1.480) & \textbf{0.815 (1.446)} \\
    8 & 0.812 (1.440) & 0.816 (1.440) & 0.816 (1.432) & 0.820 (1.434) & 0.799 (1.494) & 0.806 (1.479) & \textbf{0.816 (1.437)} \\
    9 & 0.811 (1.436) & 0.817 (1.435) & 0.816 (1.430) & 0.821 (1.428) & 0.801 (1.487) & 0.807 (1.473) & \textbf{0.816 (1.432)} \\
    10 & 0.811 (1.435) & 0.816 (1.432) & 0.816 (1.427) & 0.820 (1.429) & 0.800 (1.485) & 0.806 (1.471) & \textbf{0.816 (1.431)} \\
    \midrule
    \textbf{Average} & 0.807 (1.458) & 0.813 (1.453) & 0.812 (1.452) & 0.817 (1.446) & 0.795 (1.506) & 0.803 (1.488) & \\
    \bottomrule
  \end{tabular}
\end{table}


\begin{table}[htbp]
  \centering
  \caption{Effect of the upper filtration threshold on PDBbind-v2013.
    Each entry reports the mean Pearson correlation coefficient (PCC) and
    root mean squared error (RMSE) in parentheses, averaged across five random seeds.
    The complex filtration starts at \(2\,\text{\AA}\) with a step size of
    \(0.5\,\text{\AA}\). The ligand filtration ends at \(6\,\text{\AA}\).
    The Average column gives the unweighted mean of the displayed scores across the 4 feature combinations at each threshold.
    The bottom row averages each feature combination across the seven thresholds.}
  \label{tab:plsl-filtration-mean-v2013}
  \footnotesize
  \setlength{\tabcolsep}{1.8pt}
  \begin{tabular}{@{}rccccc@{}}
    \toprule
    \shortstack{Upper bound\\(\AA)} & \shortstack{Complex\\\(L_0\)} & \shortstack{Complex\\\(L_1\)} & \shortstack{Complex \(L_0\)\\+ ligand \(L_0\)} & \shortstack{Complex \(L_1\)\\+ ligand \(L_1\)} & Average \\
    \midrule
    4 & 0.787 (1.467) & 0.790 (1.469) & 0.794 (1.446) & 0.797 (1.451) & \textbf{0.792 (1.458)} \\
    5 & 0.790 (1.454) & 0.799 (1.453) & 0.793 (1.445) & 0.801 (1.444) & \textbf{0.796 (1.449)} \\
    6 & 0.789 (1.454) & 0.797 (1.451) & 0.793 (1.441) & 0.800 (1.441) & \textbf{0.795 (1.447)} \\
    7 & 0.792 (1.444) & 0.799 (1.445) & 0.795 (1.436) & 0.799 (1.442) & \textbf{0.796 (1.442)} \\
    8 & 0.793 (1.440) & 0.798 (1.442) & 0.795 (1.435) & 0.800 (1.438) & \textbf{0.797 (1.439)} \\
    9 & 0.792 (1.442) & 0.798 (1.441) & 0.794 (1.434) & 0.799 (1.440) & \textbf{0.796 (1.439)} \\
    10 & 0.791 (1.443) & 0.798 (1.440) & 0.795 (1.434) & 0.799 (1.438) & \textbf{0.796 (1.439)} \\
    \midrule
    \textbf{Average} & 0.791 (1.449) & 0.797 (1.449) & 0.794 (1.439) & 0.799 (1.442) & \\
    \bottomrule
  \end{tabular}
\end{table}

\begin{table}[htbp]
  \centering
  \caption{Effect of the upper filtration threshold on PDBbind-v2016.
    Each entry reports the mean Pearson correlation coefficient (PCC) and
    root mean squared error (RMSE) in parentheses, averaged across five random seeds.
    The complex filtration starts at \(2\,\text{\AA}\) with a step size of
    \(0.5\,\text{\AA}\). The ligand filtration ends at \(6\,\text{\AA}\).
    The Average column gives the unweighted mean of the displayed scores across the 4 feature combinations at each threshold.
    The bottom row averages each feature combination across the seven thresholds.}
  \label{tab:plsl-filtration-mean-v2016}
  \footnotesize
  \setlength{\tabcolsep}{1.8pt}
  \begin{tabular}{@{}rccccc@{}}
    \toprule
    \shortstack{Upper bound\\(\AA)} & \shortstack{Complex\\\(L_0\)} & \shortstack{Complex\\\(L_1\)} & \shortstack{Complex \(L_0\)\\+ ligand \(L_0\)} & \shortstack{Complex \(L_1\)\\+ ligand \(L_1\)} & Average \\
    \midrule
    4 & 0.823 (1.306) & 0.832 (1.283) & 0.829 (1.286) & 0.839 (1.264) & \textbf{0.831 (1.285)} \\
    5 & 0.830 (1.285) & 0.837 (1.273) & 0.834 (1.271) & 0.843 (1.256) & \textbf{0.836 (1.271)} \\
    6 & 0.832 (1.272) & 0.837 (1.268) & 0.837 (1.258) & 0.843 (1.252) & \textbf{0.837 (1.263)} \\
    7 & 0.837 (1.258) & 0.838 (1.263) & 0.839 (1.250) & 0.843 (1.247) & \textbf{0.839 (1.255)} \\
    8 & 0.839 (1.252) & 0.839 (1.257) & 0.840 (1.244) & 0.843 (1.246) & \textbf{0.840 (1.250)} \\
    9 & 0.841 (1.245) & 0.841 (1.255) & 0.842 (1.241) & 0.843 (1.245) & \textbf{0.842 (1.247)} \\
    10 & 0.840 (1.245) & 0.842 (1.249) & 0.843 (1.237) & 0.844 (1.241) & \textbf{0.842 (1.243)} \\
    \midrule
    \textbf{Average} & 0.835 (1.266) & 0.838 (1.264) & 0.838 (1.255) & 0.843 (1.250) & \\
    \bottomrule
  \end{tabular}
\end{table}

For the main-text benchmark results, we used Complex \(L_1\) + Ligand \(L_1\), with upper filtration thresholds of \(8\,\text{\AA}\) for the complex and \(6\,\text{\AA}\) for the ligand. For the three PDBbind datasets, Table~\ref{table: PDBbind-predictions-references} lists the PCC values for our models and the published methods compared in Figure~\ref{fig:pdbbind_results}.

\begin{table}[htb!]
	\footnotesize
	\centering
	\setlength{\tabcolsep}{3pt}
	\begin{tabular}{c c c c c c}
		\toprule
		\multicolumn{2}{c}{PDBbind-v2007} &  \multicolumn{2}{c}{PDBbind-v2013} & \multicolumn{2}{c}{PDBbind-v2016} \\
		\midrule
		Methods &  $R$ & Methods &  $R$ & Methods &  $R$ \\
		\midrule
		Our model   &  0.834  & Our model  &   0.816 &  Our model  &  0.858 \\
		PerSpect-ML  \cite{meng2021persistent} &  0.836  & TopBP-ML  \cite{cang2018representability} &   0.804 &  TopBP-DL  \cite{cang2018representability} &   0.848 \\
		AGL-Score  \cite{nguyen2019agl} &  0.83  & PerSpect-ML  \cite{meng2021persistent} &   0.793 &  PPS-ML  \cite{liu2023persistent} &   0.843 \\
		PPS-ML  \cite{liu2023persistent} &  0.827  & PPS-ML  \cite{liu2023persistent} &   0.791 &  PerSpect-ML  \cite{meng2021persistent} &   0.84 \\
		EISA-Score  \cite{rana2022eisa} &  0.825  & OnionNet  \cite{zheng2019onionnet} &   0.782 &  AGL-Score  \cite{nguyen2019agl} &   0.835 \\
		PotentialNet  \cite{feinberg2018potentialnet} &  0.822  & PLEC-nn  \cite{liu2023persistent} &   0.774 &  KDeep  \cite{zheng2019onionnet} &   0.82 \\
		RF:VinaElem  \cite{rana2023geometric} &  0.803  & PLEC-linear  \cite{liu2023persistent} &   0.757 &  PLEC-nn  \cite{liu2023persistent} &   0.817 \\
		RF-Score  \cite{ballester2010machine} &  0.776  & RF:VinaElem  \cite{liu2023persistent} &   0.752 &  PLEC-linear  \cite{liu2023persistent} &   0.817 \\
		ID-score  \cite{rana2023geometric} &  0.753  & $\Delta$ vinaRF20  \cite{liu2023persistent} &   0.686 &  OnionNet  \cite{zheng2019onionnet} &   0.816 \\
		$\Delta$ vinaRF20  \cite{rana2023geometric} &  0.732  & X-ScoreHM  \cite{li2014comparative} &   0.614 &  TNet-BP  \cite{cang2017topologynet} &   0.81 \\
		SVR-score  \cite{rana2023geometric} &  0.726  & $\Delta$ SAS  \cite{li2014comparative} &   0.606 &  Pafnucy  \cite{stepniewska2018development} &   0.78 \\
		RF:Cyscore  \cite{rana2023geometric} &  0.687  & ChemPLP@Gold  \cite{li2014comparative} &   0.579 &  X-Score  \cite{li2021machine} &   0.631 \\
		Cyscore  \cite{rana2023geometric} &  0.66  & PLP1@DS  \cite{li2014comparative} &   0.568 &  X-ScoreHS  \cite{dittrich2018converging} &   0.629 \\
		X-scoreHM  \cite{cheng2009comparative} &  0.644  & Auto Dock Vina  \cite{liu2023persistent} &   0.564 &  $\Delta$ SAS  \cite{liu2023persistent} &   0.625 \\
		DrugScoreCSD  \cite{cheng2009comparative} &  0.569  & G-Score@SYBYL  \cite{li2014comparative} &   0.558 &  ASP@GOLD  \cite{rana2023geometric} &   0.617 \\
		ChemScore@SYBYL  \cite{cheng2009comparative} &  0.555  & ASP@GOLD  \cite{li2014comparative} &   0.556 &  ChemPLP@GOLD  \cite{rana2023geometric} &   0.614 \\
		Autodock Vina  \cite{liu2023persistent} &  0.554  & ASE@MOE  \cite{li2014comparative} &   0.544 &  X-ScoreHM  \cite{liu2023persistent} &   0.609 \\
		PLP1@DS  \cite{liu2023persistent} &  0.545  & ChemScore@GOLD  \cite{li2014comparative} &   0.536 &  Autodock Vina  \cite{liu2023persistent} &   0.604 \\
		ASP@GOLD  \cite{cheng2009comparative} &  0.534  & D-Score@SYBYL  \cite{li2014comparative} &   0.526 &  DrugScore2018  \cite{dittrich2018converging} &   0.602 \\
		G-Score@SYBYL  \cite{cheng2009comparative} &  0.492  & Alpha-HB@MOE  \cite{li2014comparative} &   0.511 &  DrugScoreCSD  \cite{liu2023persistent} &   0.596 \\
		LUDI3@DS  \cite{cheng2009comparative} &  0.487  & LUDI3@DS  \cite{li2014comparative} &   0.487 &  ASE@MOE  \cite{liu2023persistent} &   0.591 \\
		LigScore2@DS  \cite{cheng2009comparative} &  0.464  & GoldScore@GOLD  \cite{li2014comparative} &   0.483 &  ChemScore@SYBYL  \cite{liu2023persistent} &   0.59 \\
		GlideScore-XP  \cite{cheng2009comparative} &  0.457  & Affinity-dG@MOE  \cite{li2014comparative} &   0.482 &  PLP1@DS  \cite{rana2023geometric} &   0.581 \\
		PMF@DS  \cite{cheng2009comparative} &  0.445  & NHA  \cite{liu2023persistent} &   0.478 &  ChemScore@Gold  \cite{rana2023geometric} &   0.574 \\
		ChemScore@GOLD  \cite{cheng2009comparative} &  0.441  & MWT  \cite{liu2023persistent} &   0.473 &  G-Score@SYBYL  \cite{rana2023geometric} &   0.572 \\
		
		\bottomrule
	\end{tabular}
	\caption{Comparison of the reported R of various predicting methods on the three PDBbind datasets.}
	\label{table: PDBbind-predictions-references}
\end{table}

\subsection{LBA30 and LBA60 datasets}

Table~\ref{tab:lba_plsl_sequence_consensus} provides the individual results
for the sequence-only model, two structural feature configurations, and
their equal-weight prediction averages on the ATOM3D LBA30 and LBA60
splits \cite{townshend2020atom3d}. These results include the complex-only
ablation as well as the complex-plus-ligand model discussed in the main
text. Adding the ligand descriptor to complex \(L_1\) changes PCC/RMSE
from 0.622/1.336 to 0.626/1.330 on LBA30 and from 0.792/1.243
to 0.796/1.232 on LBA60. The table also reports the corresponding
sequence-only and consensus results for comparison.

\begin{table}[t]
\centering
\caption{Test-set performance on the ATOM3D LBA30 and LBA60 benchmarks.
PCC is the Pearson correlation coefficient, and RMSE is reported in
$pK$ units. For each model, we compute PCC and RMSE separately for each
of 10 random seeds and report the mean of each metric across the 10 runs.
In rows that include both structural and sequence inputs, the consensus
assigns equal weight to the corresponding LSS model and the Transformer-based sequence model.}
\label{tab:lba_plsl_sequence_consensus}
\begin{tabular}{@{}lcccc@{}}
\toprule
& \multicolumn{2}{c}{LBA30 ($n=490$)}
& \multicolumn{2}{c}{LBA60 ($n=452$)} \\
\cmidrule(lr){2-3}\cmidrule(l){4-5}
Model & PCC $\uparrow$ & RMSE $\downarrow$
      & PCC $\uparrow$ & RMSE $\downarrow$ \\
\midrule
Sequence model
  & 0.535 & 1.426 & 0.794 & 1.251 \\
Complex $L_1$
  & 0.622 & 1.336 & 0.792 & 1.243 \\
Complex $L_1$ + sequence
  & 0.609 & 1.336 & 0.809 & 1.207 \\
Complex $L_1$ + ligand-only $L_1$
  & \textbf{0.626} & \textbf{1.330} & 0.796 & 1.232 \\
Complex $L_1$ + ligand-only $L_1$ + sequence
  & 0.611 & 1.334 & \textbf{0.811} & \textbf{1.201} \\
\bottomrule
\end{tabular}
\end{table}

\section{Pretrained molecular language models}\label{sec:models}

\subsection{Transformer-based protein language model}

Transformer-based protein language models, such as Evolutionary
Scale Modeling (ESM) \cite{rives2021biological}, learn informative
protein representations through pretraining on large protein
sequence databases and have demonstrated remarkable performance
in various protein-related prediction tasks. In this work, we
employ the ESM-2 model, specifically the
\texttt{esm2\_t33\_650M\_UR50D} variant, to generate protein
sequence descriptors. The model comprises 33 Transformer layers
with approximately 650 million parameters and an embedding
dimension of 1280.

For each protein sequence, residue-level embeddings are obtained
from the final Transformer layer and averaged across all residue
positions to produce a fixed-length representation. The resulting
1280-dimensional vector serves as the sequence-based protein
descriptor for subsequent machine learning.

\subsection{Transformer-based small-molecule language model}

We use a Transformer-based molecular language model to learn
molecular representations directly from SMILES sequences
\cite{chen2021extracting}. This model has demonstrated strong
performance in machine learning tasks involving small molecules
\cite{shen2023svsbi}. It was pretrained on more than 700 million
SMILES strings collected from several large-scale chemical
databases, including ChEMBL, PubChem, and ZINC. Three pretrained
variants, namely model-C, model-CP, and model-CPZ, were released
using different combinations of these pretraining datasets.
In this study, we use model-CPZ to extract sequence-based
representations of ligands.

For each ligand, model-CPZ generates a \(256 \times 512\)
representation, where 256 is the maximum sequence length and
512 is the embedding dimension. We obtain a fixed-length
molecular representation by extracting the embedding of the
first token, yielding a 512-dimensional feature vector for
each ligand. This vector serves as the SMILES-based ligand
representation in our machine learning models.

\section{Evaluation metrics}\label{sec:metrics}

We evaluate the predictive performance of our binding affinity
models using two standard metrics: the Pearson correlation
coefficient (PCC) and the root mean squared error (RMSE).
PCC measures the strength of the linear correlation between
experimental and predicted binding affinities and is defined as
\begin{align*}
    \mathrm{PCC} =
    \frac{\sum_{m=1}^{M} (y_m^{e} - \bar{y}^{e})(y_m^{p} - \bar{y}^{p})}
    {\sqrt{\sum_{m=1}^{M} (y_m^{e} - \bar{y}^{e})^{2}}
    \sqrt{\sum_{m=1}^{M} (y_m^{p} - \bar{y}^{p})^{2}} },
\end{align*}
where \(y_m^{e}\) and \(y_m^{p}\) denote the experimental and
predicted binding affinities, respectively, for the \(m\)-th
complex. The quantities \(\bar{y}^{e}\) and \(\bar{y}^{p}\)
represent the corresponding sample means, and \(M\) is the
number of complexes being evaluated.

RMSE measures the magnitude of prediction errors and is
calculated as
\begin{align*}
    \mathrm{RMSE} =
    \sqrt{\frac{1}{M} \sum_{m=1}^{M}
    (y_m^{e} - y_m^{p})^{2}}.
\end{align*}

We use both metrics to assess model performance on the three
PDBbind benchmarks. The original binding affinity labels,
reported as \(pK_d\), are converted to binding free energies
\(\Delta G\), in kcal/mol, by multiplying by the conversion
factor 1.3633 \cite{feng2025mayer}.

\section{Additional examples of local sheaf Laplacians}\label{sm:examples}
\begin{figure}[!htbp]
\centering
\includegraphics[width=\linewidth,trim=0bp 3bp 0bp 0bp,clip]{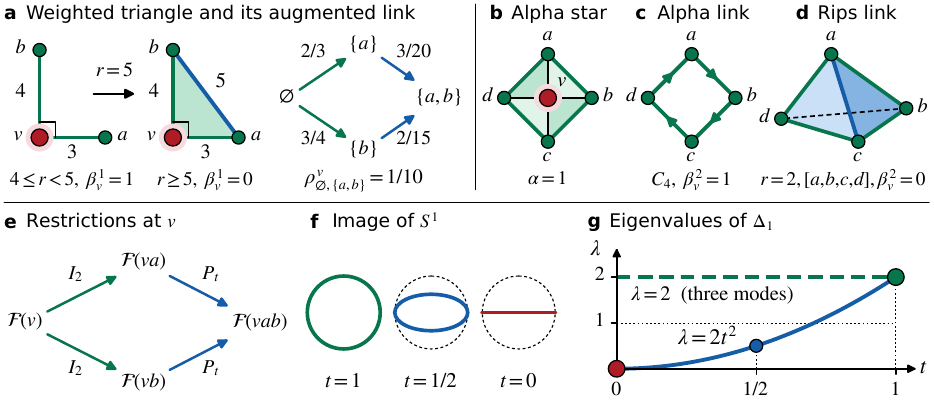}
\figurecaptionspacing
\caption{Local spectra and persistence in three examples. (a) The link edge appears at Rips threshold $5$. The arrows in the augmented link show the induced restrictions. (b)--(d) The Alpha link retains a cycle at radius $1$, while the Rips link is a full tetrahedron at threshold $2$. (e)--(g) A rank-two sheaf on a fixed triangle has a local eigenvalue $2t^2$ that vanishes when $P_t$ loses rank.}
\label{fig:sm-comparison}
\end{figure}

We use the augmented link construction of Section~\ref{sec:plsl-link}. Figure~\ref{fig:sm-comparison} shows how a new link edge, a change of complex, and a loss of rank affect the local spectrum.

\subsection{A weighted triangle}\label{sm:weighted-triangle}
In Figure~\ref{fig:sm-comparison}(a), take $v=(0,0)$, $a=(3,0)$, and $b=(0,4)$. To illustrate the role of the singleton factors in \eqref{eq:lsl-induced-weight}, set $(f(v),f(a),f(b))=(1,2,3)$ and $\Phi(i,j)=1/\|x_i-x_j\|_2$. For $4\le r<5$, the Rips link consists of two isolated vertices. In augmented link coordinates, $A=b_v=(2/3,3/4)^{\mathsf T}$ and $d_0=0$. By \eqref{eq:lsl-split}, $L_1(v;r)=b_vb_v^{\mathsf T}$ has eigenvalue $145/144$ along $b_v$, and $h=(9,-8)^{\mathsf T}$ spans its kernel.

At $r=5$, the edge $[a,b]$ completes the triangle, whose weight is $1/10$. Both paths from the empty face to the link edge give this same restriction. Dividing by the weights of $[v,a]$ and $[v,b]$ and inserting the incidence signs gives the induced link coboundary
\[
 d_0=(-3/20,\ 2/15)=-h^{\mathsf T}/60,\qquad d_0b_v=0 .
\]
The new term $d_0^{\mathsf T}d_0$ sends $h$ to $(29/720)h$ and annihilates $b_v$. Direct restriction of the original sheaf to $[a,b]$ would give $(-3/5,2/5)$ with squared norm $13/25$. This difference shows why the coface restrictions in \eqref{eq:lsl-induced} enter the spectrum.

Both early neighbors lie in one component of the late link. Hence Proposition~\ref{prop:plsl-components} gives $\beta_v^{1;4,5}=0$. Since no new degree-one coordinates appear, $\Delta_1^{v;4,5}$ has the same spectrum as $L_1(v;5)$, namely $\{29/720,145/144\}$.

\subsection{Comparison of Rips and Alpha complexes}
For Figure~\ref{fig:sm-comparison}(b)--(d), take the constant real sheaf on five points with center $v=(0,0)$ and outer vertices $a=(0,1)$, $b=(1,0)$, $c=(0,-1)$, and $d=(-1,0)$. Compare the Vietoris--Rips threshold $r$ with the Alpha radius $\alpha=r/2$. By Theorem~\ref{thm:lsl-unitary}, the local degree-two operator acts on link edges. At $r=\sqrt2$, both links are four-cycles with spectrum $\{0,2,2,4\}$ in this degree.

The four incident triangles have empty open circumdisks of radius $1/\sqrt2$. Neither opposite pair can be a Delaunay edge because its midpoint is $v$. The Alpha link therefore remains a cycle at $\alpha=1$. At $r=2$, the Rips link is a full $3$-simplex. Each link edge has two endpoints and two incident triangles, and the off-diagonal terms from shared vertices and triangles cancel. Hence $L_2(v;2)=4I_6$ for Rips. The local degree-two class persists from $\alpha=1/\sqrt2$ to $\alpha=1$ in the Alpha filtration. Its counterpart disappears between $r=\sqrt2$ and $r=2$ in the Rips filtration.

\subsection{Rank-dependent spectral transitions}
Give every nonempty face of a filled triangle $[v,a,b]$ the stalk $\mathbb R^2$ with its Euclidean inner product. Use identity maps from vertices to edges and $P_t=\operatorname{diag}(1,t)$ from each proper nonempty face to the triangle, as in Figure~\ref{fig:sm-comparison}(e)--(g). Here $t\in[0,1]$ parametrizes the maps on a fixed complex. The augmented link operators are $A=(I_2,I_2)^{\mathsf T}$ in block notation and $d_0=(-P_t,\ P_t)$. For $z\in\mathbb R^2$, the symmetric pairs $(z,z)$ and antisymmetric pairs $(z,-z)$ form orthogonal subspaces. On these subspaces, $AA^{\mathsf T}+d_0^{\mathsf T}d_0$ acts by $2I_2$ and $2P_t^{\mathsf T}P_t$, respectively. Its spectrum is $\{2t^2,2,2,2\}$. At $t=0$, the vector $(e_2,-e_2)$ becomes harmonic, where $e_2=(0,1)^{\mathsf T}$. The scalar model in Proposition~\ref{prop:lsl-scalar} excludes such rank changes.

\section{Persistent harmonic sheaves and global restriction}\label{sm:persistent}
For $K_s\subseteq K_t$, let $r_\sigma^{s,t}$ restrict cochains at $\sigma$ from $K_t$ to $K_s$. Theorem~\ref{thm:hodge} identifies the persistent kernel with the image of the harmonic transfer $T_\sigma^{k;s,t}=P_{\sigma,s}^k r_\sigma^{s,t}|_{\Hh_{\sigma,t}^k}$. We combine this transfer with the face maps $B$ and $R$ of \eqref{eq:transfer} in Section~\ref{sec:harmonic}. The resulting maps describe harmonic persistence~\cite{lslBC} in cohomology. We work on $K_t$, use zero stalks for faces absent at $s$, and suppress the fixed degree $k$ on $T$, $B$, and $R$.

\subsection{Compatibility across faces and scales}
For $\sigma\subseteq\tau$, both $r_\sigma^{s,t}J_{\tau\sigma,t}$ and $J_{\tau\sigma,s}r_\tau^{s,t}$ keep the early cofaces of $\tau$ and include them among the early cofaces of $\sigma$.

\begin{theorem}\label{thm:commute}
For $s\le t\le u$ and $\sigma\subseteq\tau$, the transfers are contractions satisfying
\begin{equation}\label{eq:natural}
 T_\sigma^{s,u}=T_\sigma^{s,t}T_\sigma^{t,u},\qquad
 T_\sigma^{s,t}B_{\tau\sigma,t}=B_{\tau\sigma,s}T_\tau^{s,t}.
\end{equation}
Consequently, $(T^{s,t})^*:\HH_s^k\to\HH_t^k$ is a sheaf morphism.
\end{theorem}
\begin{proof}
Apply Lemma~\ref{lem:projection} to the composition of coordinate restrictions and to the commuting square for $r$ and $J$. This gives both identities in \eqref{eq:natural}. Contractivity follows from $\|r_\sigma^{s,t}\|\le1$, and taking adjoints in the second identity gives the sheaf morphism.
\end{proof}

\subsection{The sheaf of persistent kernels}\label{sec:persistent-kernels}
Following the local homology perspective of Cesa and Behboodi~\cite{lslCB}, we consider the classes that survive on each face. Set $I_\sigma=I_\sigma^{s,t}=\ker\Delta_k^{\sigma;s,t}$ and let $\Pi_\sigma$ project $\Hh_{\sigma,s}^k$ orthogonally onto $I_\sigma$.

\begin{theorem}\label{thm:image}
The stalks $I_\sigma$ with the compressed restrictions
\begin{equation}\label{eq:compressed}
 R_{\sigma\tau}^{s,t}=
 \Pi_\tau R_{\sigma\tau,s}|_{I_\sigma}
\end{equation}
form a cellular sheaf $\II_{s,t}^k$, called the persistent harmonic sheaf. The projections $\HH_s^k\to\II_{s,t}^k$ are a quotient morphism. The maps $(T_\sigma^{s,t})^*|_{I_\sigma}$ identify this sheaf with the image subsheaf of $(T^{s,t})^*:\HH_s^k\to\HH_t^k$. This last identification need not be an isometry.
\end{theorem}
\begin{proof}
Equation~\eqref{eq:natural} gives $B_{\tau\sigma,s}I_\tau\subseteq I_\sigma$. The restricted $B$ maps therefore compose. Their adjoints are exactly \eqref{eq:compressed}. Equivalently, $R_{\sigma\tau,s}$ maps $I_\sigma^\perp$ into $I_\tau^\perp$, so the quotient maps commute with restriction. The kernel of $(T_\sigma^{s,t})^*$ is $I_\sigma^\perp$. Hence its restriction to $I_\sigma$ is a bijection onto its image and the bijections respect face maps.
\end{proof}

\begin{figure}[!htbp]
\centering
\includegraphics[width=\linewidth,trim=0bp 6bp 0bp 0bp,clip]{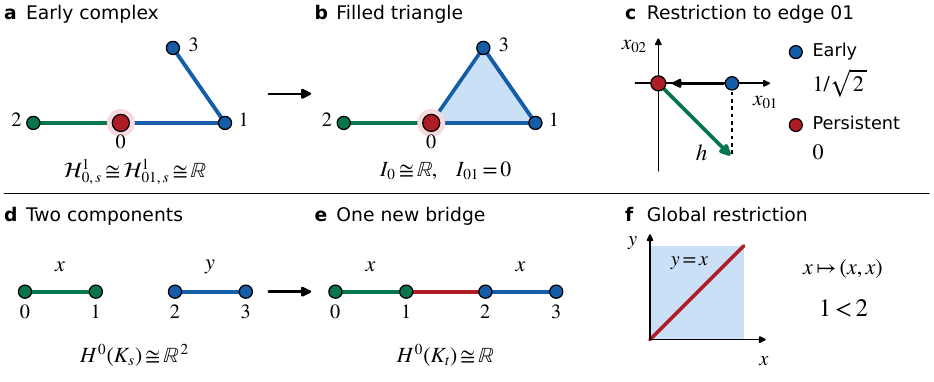}
\figurecaptionspacing
\caption{Persistent kernels with constant real coefficients. (a)--(b) Filling triangle $013$ kills the class at edge $01$ while the class at vertex $0$ survives. (c) The dashed line gives the $01$ coordinate of $h$ (green arrow). The projection in \eqref{eq:compressed} sends the early value $1/\sqrt{2}$ (blue) to zero (red). In (d)--(f), the bridge forces the values on the two old edges to agree. The red diagonal in (f) is the one-dimensional image of global restriction. The two old edge stalks of the image sheaf give the upper bound $2$ in \eqref{eq:global}.}
\label{fig:persistence}
\end{figure}

\begin{example}\label{ex:projection}
In Figure~\ref{fig:persistence}(a)--(c), take the constant real sheaf. At $s$, use edges $01,02,13$ and all vertices. At $t$, add $03$ and fill $013$. At vertex $0$, the link changes from two isolated vertices to one edge $13$ and one isolated vertex $2$. In the edge order $(01,02)$, the vector $h=(1,-1)^\top/\sqrt2$ survives, since it extends to a cocycle by assigning its $01$ value to $03$. At the face $01$, the new local differential into $013$ is invertible, so $I_{01}=0$. The early restriction from $0$ to $01$ sends $h$ to $1/\sqrt2$. The compressed restriction sends it to zero as required.
\end{example}

\begin{corollary}
For $s\le t\le u$, the maps $\II_{s,t}^k\to\II_{s,u}^k$ are orthogonal projections on stalks. They are sheaf morphisms and compose as the later scale increases.
\end{corollary}
\begin{proof}
By \eqref{eq:natural}, $I_\sigma^{s,u}\subseteq I_\sigma^{s,t}$. The quotient map from $\HH_s^k$ to the smaller image factors through the larger image. Projection onto nested subspaces composes.
\end{proof}

\subsection{A bound on global persistence}\label{sec:global}
Assume $H_{\sigma,a}^q=0$ for all nonempty $\sigma$, $a\in\{s,t\}$ and $q\ne d$, with the same $d$ at both scales. For graphs, this holds with $d=1$ if the incident restrictions at each vertex are jointly injective at both scales. Indeed, the local degree-zero coboundary is then injective at each vertex, and the local complex at an edge is concentrated in degree one. Work on $K_t$, extending missing stalks by zero.

Let $\mathcal B_a$ be the cosheaf with maps $B_{\tau\sigma,a}^d$ and boundary their signed sum. For $T:\mathcal B_t\to\mathcal B_s$, put $\mathcal N=\ker T$, $\mathcal I=\im T$ and $\mathcal Q=\operatorname{coker} T$. Taking adjoints in $\mathcal I$ gives $\II_{s,t}^d$.

\begin{theorem}\label{thm:global}
Under the common degree hypothesis, let $p=d-k\ge0$. Then we have
\begin{equation}\label{eq:global}
 \rank\bigl(H^k(K_t;\F)\to H^k(K_s;\F)\bigr)
 \ \le\ \dim\ker\Delta_p(K_t;\II_{s,t}^d).
\end{equation}
Equality holds if $H_{p-1}(\mathcal N)=0$ and $H_{p+1}(\mathcal Q)=0$. Negative degrees are zero.
\end{theorem}
\begin{proof}
Restriction commutes with $J$ and with summation over vertices in the double complex of Theorem~\ref{thm:recovery}. On vertical cohomology, only row $d$ survives, with induced map $T$. The unique graded piece in total degree $k$ identifies global restriction with $H_p(T)$.

The map factors through $H_p(\mathcal I)\cong\ker\Delta_p(K_t;\II_{s,t}^d)$ by adjointness, giving \eqref{eq:global}. The homology sequences of
\[
 0\to\mathcal N\to\mathcal B_t\to\mathcal I\to0,\qquad
 0\to\mathcal I\to\mathcal B_s\to\mathcal Q\to0
\]
give a surjection onto $H_p(\mathcal I)$ and an injection from it under the stated vanishings.
\end{proof}

\begin{example}\label{ex:bridge}
In Figure~\ref{fig:persistence}(d)--(f), take two disjoint edges $01$ and $23$ at $s$ and add the bridge $12$ at $t$, with constant real coefficients. The global degree-zero rank is one since a global section on the connected path must be constant. All early vertex stalks of $\HH_s^1$ are zero. The image has one copy of $\mathbb R$ on each of the two old edges and zero elsewhere. Thus $\dim\ker\Delta_1(K_t;\II_{s,t}^1)=2$. Here $\mathcal N$ has two vertex lines at $1,2$ and one edge line on $12$ with boundary of rank one. Hence $\dim H_0(\mathcal N)=1$. The new bridge imposes a global relation absent from the image diagram, making the bound in \eqref{eq:global} strict.
\end{example}

\bibliographystyle{siamplain}
\bibliography{refs,local_sheaf_theory}
\end{document}